%% file: twoStagePA.tex
\documentclass[10pt]{article}

 \usepackage[letterpaper,margin=1in,columnsep=0.25in]{geometry}
 \usepackage[T1]{fontenc}
 \usepackage[utf8]{inputenc}
 \usepackage{lmodern}
 \usepackage{microtype}

 \usepackage{amsmath,amssymb,amsthm}
 \usepackage{icomma}
 \usepackage{graphicx}
 \usepackage{booktabs}
 \usepackage{array}
 \usepackage[ruled,vlined]{algorithm2e}
 \usepackage[colorlinks=true,linkcolor=blue,citecolor=blue,urlcolor=blue]{hyperref}

 \newcommand{\Rset}{\mathbb{R}}
 
 \newcommand{\cL}{\mathcal{L}}
 \newcommand{\SE}{\mathrm{SE}}
 \newcommand{\SINR}{\mathrm{SINR}}
 \newcommand{\SINRhat}{\widehat{\mathrm{SINR}}}
 \newcommand{\ghat}{\widehat{\gamma}}

 \theoremstyle{definition}
 \newtheorem{theorem}{Theorem}
 \newtheorem{proposition}{Proposition}
 \newtheorem{lemma}{Lemma}
 \newtheorem{remark}{Remark}
 
 \newtheorem{definition}{Definition}

\begin{document}

\title{Scalable Two-Stage Power Allocation for Max-Min Fairness\\
in Multi-CPU Cell-Free Massive MIMO}

\author{
Jonathan N. Gois\textsuperscript{1,2},
Wesley L. Passos\textsuperscript{1,2},
Marcel W. R. da Silva\textsuperscript{3},\\
José F. de Rezende\textsuperscript{2},
Valmir C. Barbosa\textsuperscript{4}\\
\\
\textsuperscript{1}Federal University of Science and Innovation of Rio de Janeiro (UFCIRJ),\\
Rio de Janeiro, Brazil\\
\textsuperscript{2}Systems Engineering and Computer Science Program,\\
Federal University of Rio de Janeiro (UFRJ), Rio de Janeiro, Brazil\\
\textsuperscript{3}Federal Rural University of Rio de Janeiro (UFRRJ), Rio de Janeiro, Brazil\\
\textsuperscript{4}Graduate Program in Computational Sciences and Mathematical Modeling,\\
State University of Rio de Janeiro (UERJ), Rio de Janeiro, Brazil}

\date{}

\maketitle
\begin{abstract}
Max-min fair power allocation in cell-free massive MIMO is challenging when the access points (APs) are distributed among multiple central processing units (CPUs), since no single CPU has all the channel information needed to evaluate the users' true signal-to-interference-plus-noise ratios (SINRs). We propose a distributed method split into two stages. In the first stage, each AP applies fractional power control using only large-scale fading coefficients. In the second, the CPUs iteratively balance the user SINRs under per-AP power constraints, exchanging only aggregate amplitude matrices: each CPU sends a number of real values that depends only on the number of users, regardless of the number of APs. We prove that this exchange exactly reconstructs the SINRs induced by the available channel estimates and, under a reachability assumption, is dimensionally minimal among continuous, memoryless, one-shot protocols. In simulations, three iterations raise the median minimum spectral efficiency from 1.77 to 2.34 bit/s/Hz with maximum-ratio precoding and from 2.22 to 3.15 bit/s/Hz with partial minimum mean-square error (P-MMSE) precoding, whereas local regularized zero-forcing and local P-MMSE precoding show no appreciable gain over their best local allocation at this budget. The proposed distributed method is therefore scalable with network densification, as more APs can be deployed without increasing the size of the messages exchanged between CPUs.

\bigskip
\noindent
\textbf{Keywords:}
Cell-free massive MIMO,
Max-min fairness,
Power allocation,
Distributed power control,
Multi-CPU,
Scalability.
\end{abstract}

% ------------------------------------------------------
% Main text
% ------------------------------------------------------

\section{Introduction}
\label{sec:int}

Cell-free massive MIMO (CF-mMIMO) is a network architecture in which a large number of geographically distributed access points (APs), connected to one or more central processing units (CPUs), jointly and coherently serve user equipments (UEs) on the same time-frequency resource~\cite{Ngo2017,Nayebi2017,Interdonato2019,Zhang2019paradigm}. Under suitable propagation and processing conditions, the architecture can retain favorable propagation and channel hardening from co-located massive MIMO~\cite{Marzetta2010,Larsson2014,Bjornson2017book}, while adding macro-diversity through geographically separated APs. A central motivation is to offer a uniformly good service, as reflected in lower-tail and minimum-rate metrics. In the settings studied in~\cite{Ngo2017}, the 5th-percentile (95\%-likely) per-user spectral efficiency (SE) exceeds that of small-cell networks. Under the centralized implementation and MMSE-processing regimes evaluated in~\cite{Bjornson2020competitive}, CF-mMIMO operation can also outperform cellular massive MIMO. These lower-tail gains motivate max-min fairness, which maximizes the SE of the worst-served user, as a relevant objective for downlink power allocation~\cite{Ngo2017,Nayebi2017,Chakraborty2021}.

The original formulation of CF-mMIMO, in which every AP serves every UE, is not scalable under the requirement that per-node channel estimation, processing, and fronthaul loads remain bounded as the number of UEs grows~\cite{Interdonato2019scalability,Bjornson2020}. User-centric operation, in which each UE is served only by a small cluster of nearby APs, restores scalability while retaining most of the performance~\cite{Buzzi2017,Bjornson2020,Ammar2021_survey,Demir2021}. A second, less studied source of non-scalability is the CPU itself. The single CPU can become a processing and fronthaul bottleneck in large deployments, so practical architectures partition the APs among several CPUs~\cite{Interdonato2019,Bjornson2020,Li2022,Ranjbar2022,Ngo2024}. Because such clustering is user-centric rather than CPU-centric, a UE near the boundary between two CPU regions is routinely served by APs attached to different CPUs. Any network-wide optimization then becomes a distributed problem whose cost is the information exchanged between CPUs over the backhaul.

Max-min power allocation is a demanding instance of this problem. The downlink SINR of a UE depends on the coherent sum of the contributions of its serving APs and on the interference generated by transmissions to other UEs. When these APs belong to different CPUs, no CPU can compute the network-wide SINR from local channel-state information (CSI) alone. Though resulting in a crucial benchmark, in practice this computation would require gathering all the necessary CSI and solving the max-min allocation through bisection and conic feasibility problems~\cite{Ngo2017,Nayebi2017}; the general convex-optimization and conic-precoding foundations are given in~\cite{Boyd2004,Wiesel2006}. This, of course, conflicts with the distributed processing objective of a multi-CPU architecture. A low-complexity alternative is to let each AP allocate power from large-scale statistics, as in fractional power control (FPC)~\cite{NikbakhtLozano2020,Demir2021}, although this can reduce fairness relative to an optimized allocation. Intermediate designs exchange large-scale information for power control~\cite{Kim2024} or cooperate in clustering decisions~\cite{Ikami2023}; they do not target the same reconstruction of the instantaneous effective-channel SINR that is part of this paper's proposal.

This proposal comprises a two-stage allocation that balances centralized optimization and purely local heuristics. In the first stage, each AP computes a feasible FPC allocation from the large-scale fading coefficients (LSFCs) of the UEs it serves, without inter-CPU exchange. The second stage is distributed and iterative. The coherent amplitude received by UE $k$ from the transmission intended for UE $i\neq k$ is a sum over APs and can therefore be decomposed into local partial amplitudes, one per CPU. Each CPU computes a $K\times K$ matrix from the channel estimates available at its APs; an all-reduce sum then reconstructs at every CPU the network-wide amplitude matrix induced by this available-CSI effective-channel tensor. It consequently yields the SINR associated with that tensor, without exchanging per-AP channel estimates. With $K$ denoting the total number of UEs, the exchanged logical message comprises $2K^2 -K$ real values per participating CPU, independent of the number of APs. We also characterize the information that each CPU must communicate to reconstruct exactly the SINRs induced by the available channel estimates. Under the stated assumptions regarding inter-CPU communication (the so-called reachability assumptions in Theorem~\ref{thm:interface}), any continuous, memoryless, one-shot protocol must preserve enough information to recover each CPU’s local aggregate amplitude matrix. Consequently, its message cannot use fewer real-valued coordinates than stated above.

With SINRs available at every CPU, the second-stage update is a classical power-control iteration. Each CPU rescales the transmission amplitudes of every UE by the square root of the ratio between the current worst-user SINR and the UE's own SINR, and then renormalizes the power of each of its APs to the per-AP budget. We show that, for fixed power-splitting directions, the first operation is exactly one Foschini-Miljanic update~\cite{FoschiniMiljanic1993} with the target set to the current worst-user SINR, i.e., one iteration of a standard interference function in the Yates framework~\cite{Yates1995}. The renormalization is the per-AP counterpart of the power constraint in constrained power control~\cite{Grandhi1995}; unlike per-user clipping, it changes the relative weights of the APs serving a UE, which is why the worst-user SINR is not monotonic along the iterations. We explain how per-AP renormalization changes the users’ power-splitting directions, so the non-degradation guarantee established for the scaling step alone does not automatically extend to the complete refinement. We then evaluate numerically how the refinement affects the true minimum SE and how its performance depends on the number of iterations. The true worst-user SE peaks after one to three iterations and then recedes, and the SINR reconstructed by the CPUs is optimistic, because it omits the interference between clusters, so a stopping rule based only on the reconstructed SINR may fail to detect when additional iterations begin to reduce the true minimum SE.
These observations motivate using a small, fixed number of refinement iterations. In the evaluated scenarios, stopping after three iterations yields a minimum SE that is $0.06$–$0.36$~bit/s/Hz below that obtained by selecting the best iterate using the true SINR, depending on the precoder. This idealized selection is used only as a performance reference, since the true SINR is unavailable to the CPUs.

\subsection{Contributions}
\label{subsec:contrib}

A summary of our contributions in this paper is given next.

\begin{enumerate}
\item We prove that the sum of the CPUs' local $K\times K$ amplitude matrices yields, at every CPU, the SINR induced by the available channel estimates. Under the reachability assumptions of Theorem~\ref{thm:interface}, the dense $(2K^2-K)$-real exchange is minimal among continuous, memoryless, one-shot exchange protocols with real-valued messages. 
\item We show that, for fixed power-splitting directions and before per-AP renormalization, the second-stage scaling is a Yates-style update towards the current worst-user SINR (Proposition~\ref{prop:yates_step}) and does not decrease the worst-user SINR for exponents up to $0.5$ (Lemma~\ref{lem:yates}). We explain how per-AP renormalization changes the users' power-splitting directions, clarifying why the non-degradation guarantee of the isolated scaling step does not extend directly to the complete refinement (Section~\ref{subsec:renorm}).
\item We extend the exact second-order-cone program (SOCP) max-min benchmark from maximum-ratio precoding to the local MMSE family and a phase-aligned version of the partial MMSE precoder (Lemma~\ref{lem:selfgain}), giving each precoder its own certified optimum.
\item We report a reproducible study on a common bank of $1{,}000$ channel realizations with four precoders, five initializations, three pilot-contamination levels, and three reporting conventions that separate deployable results from the upper envelope.
\end{enumerate}

We organize the remainder of the paper in the following manner. Section~\ref{sec:related} reviews related work. Section~\ref{sec:sys} presents the system model and the precoders. Section~\ref{sec:power} formulates the max-min problem and the SOCP benchmark. 
%Section~\ref{sec:dsinr} establishes the distributed SINR reconstruction and its minimality. 
Section~\ref{sec:method} describes the two-stage proposal and its computational complexity and communication cost. Section~\ref{sec:theo} estabilishes feasibility and bounds the performance of the iterates. Section~\ref{sec:results} reports computational results, and Section~\ref{sec:conc} concludes.

\section{Related Work}
\label{sec:related}

%The development of cell-free massive MIMO has been closely connected to the search for architectures and algorithms that can provide high SE without incurring the computational and fronthaul costs of a fully centralized implementation. The original cell-free formulation by Ngo \emph{et al.}~\cite{Ngo2017} established the basic architecture in which a large number of distributed access points (APs) jointly serve all user equipments (UEs), replacing the conventional cell boundaries by a cooperative network. In the same line, Nayebi \emph{et al.}~\cite{Nayebi2017} investigated the downlink power-control problem and formulated max-min fairness under per-AP power constraints; their solution relied on a bisection procedure in which each feasibility problem is reformulated as a second-order cone program (SOCP), following the conic treatment of SINR constraints developed by Wiesel \emph{et al.}~\cite{Wiesel2006}. These works established an important baseline for cell-free networks: although joint processing can substantially improve the uniformity of the users' rates, achieving max-min fairness requires solving a network-wide optimization problem whose complexity grows with the system size.
The development of CF-mMIMO has been closely connected to the search for architectures and algorithms that can provide high SE without incurring the computational and fronthaul costs of a fully centralized implementation. The original CF-mMIMO formulation by Ngo \emph{et al.}~\cite{Ngo2017} established the basic architecture in which a large number of distributed access points (APs) jointly serve all user equipments (UEs), replacing the conventional cell boundaries with a cooperative network. In the same line, Nayebi \emph{et al.}~\cite{Nayebi2017} investigated the downlink power-control problem and formulated max-min fairness under per-AP power constraints; their solution relied on bisection over convex feasibility problems. Wiesel \emph{et al.}~\cite{Wiesel2006} developed related conic formulations of fixed-SINR constraints. These works established an important baseline for CF-mMIMO networks: although joint processing can substantially improve the uniformity of the users' rates, achieving max-min fairness requires solving a network-wide optimization problem whose complexity grows with system size.

As the limitations of the fully cooperative architecture became evident, subsequent research turned to reducing the amount of cooperation required to serve each UE. 
Buzzi and D'Andrea~\cite{Buzzi2017} introduced the user-centric CF-mMIMO architecture, in which each UE is served only by a subset of APs rather than by the entire network, an important step toward scalable implementations because the processing and signaling associated with each transmission can be restricted to a local serving cluster. Interdonato \emph{et al.}~\cite{Interdonato2019,Interdonato2019scalability} then analyzed scalability more explicitly and identified the computational, fronthaul, and coordination limitations of the canonical architecture: the favorable performance of CF-mMIMO cannot be considered independently of the mechanisms used to limit the number of APs participating in each transmission.

%Preserving the benefits of centralized processing while restricting the required channel information was addressed through scalable precoding. Bj{\"o}rnson and Sanguinetti~\cite{Bjornson2020competitive,Bjornson2020} showed that the advantage of cell-free massive MIMO over cellular massive MIMO depends critically on the quality of the channel processing, with MMSE-based processing providing substantial gains over simpler schemes; the same work introduced dynamic cooperation clustering (DCC), a systematic mechanism for deciding which AP-UE links are active that lets the network retain local processing while avoiding unnecessary cooperation, together with a taxonomy of precoding complexity spanning maximum-ratio (MR), local partial MMSE (LP-MMSE), and partial MMSE (P-MMSE) processing. Our earlier work~\cite{gois2026} extends DCC to networks with multiple CPUs by learning the AP-CPU assignment jointly with the AP-UE association, while Femenias \emph{et al.}~\cite{Femenias2023another} instead refined the precoder side of this line with the improved partial MMSE (IP-MMSE) precoder. The theoretical and practical foundations of these developments have been consolidated by Demir \emph{et al.}~\cite{Demir2021}, and more recent surveys~\cite{Ammar2021_survey,Elhoushy2022,Ajmal2024,Ngo2024} position scalable cell-free massive MIMO as a candidate architecture for beyond-5G and 6G systems.

Preserving the benefits of centralized processing while restricting the required channel information has been addressed through scalable precoding. Bj{\"o}rnson and Sanguinetti~\cite{Bjornson2020competitive,Bjornson2020} showed that the advantage of CF-mMIMO over cellular massive MIMO depends critically on the quality of channel processing, with MMSE-based processing providing substantial gains over simpler schemes. Additionally, they introduced dynamic cooperation clustering (DCC), a structured mechanism for deciding which AP-UE links should be active for the network to retain local processing while avoiding unnecessary cooperation. They also defined a taxonomy of precoding complexity spanning maximum-ratio (MR), local partial MMSE (LP-MMSE), and partial MMSE (P-MMSE) processing. Our own recent work~\cite{gois2026} extends DCC to networks with multiple CPUs by establishing AP-UE associations under a predetermined, proximity-based AP-CPU assignment. Aiming for scability, Femenias \emph{et al.}~\cite{Femenias2023another} introduced improved partial MMSE (IP-MMSE) as a scalable form of user-centric uplink processing, with an extension to downlink processing through uplink-downlink duality. 
The theoretical and practical foundations of these developments have been consolidated by Demir \emph{et al.}~\cite{Demir2021}. More recent surveys~\cite{Ammar2021_survey,Elhoushy2022,Ajmal2024,Ngo2024} position scalable CF-mMIMO as a candidate architecture for beyond-5G and 6G systems.

%These developments also motivated designs in which scalability is built directly into the network rather than imposed on top of it. Freitas \emph{et al.}~\cite{Freitas2023,Freitas2024} showed that restricting the processing capacity assigned to individual APs can be incorporated into scalable cell-free architectures, Lai \emph{et al.}~\cite{Lai2024} combined network-centric and user-centric clustering to merge geographically constrained cooperation with UE-specific serving sets, and other works have folded fronthaul and backhaul limitations directly into the clustering and association procedure~\cite{ClusteringBackhaul2024,Mobini2025,Ajmal2025}. These studies show that AP-UE association and clustering are not merely implementation details: they set the amount of local CSI, processing, and inter-node communication available to whatever power-allocation algorithm runs on top of them.
These developments also motivated designs in which scalability is built directly into the network rather than imposed on top of it. Freitas \emph{et al.}~\cite{Freitas2023,Freitas2024} showed that limits on the number of APs (or radio units (RUs)) serving each UE, together with coordination and fronthaul constraints, can be incorporated into scalable CF-mMIMO architectures. Lai \emph{et al.}~\cite{Lai2024} combined network-centric and user-centric clustering to merge geographically constrained cooperation with UE-specific serving sets. Other works have folded fronthaul and backhaul limitations directly into the clustering and association procedure~\cite{ClusteringBackhaul2024,Mobini2025,Ajmal2025}. These studies show that AP-UE association and clustering are not merely implementation details: they establish how much local CSI, processing, and communication are available to support power-allocation decisions, thereby imposing constraints on the design or choice of an algorithm.

%Power allocation itself draws on a much older theory of distributed power control in interference-limited networks. Foschini and Miljanic~\cite{FoschiniMiljanic1993} introduced a distributed target-SIR algorithm in which each transmitter updates its power by the ratio between its target and its measured SINR, Zander~\cite{Zander1992,Zander1992distributed} formulated distributed SIR balancing as an eigenvalue problem and gave iterative balancing procedures for it, and Grandhi, Zander, and Yates~\cite{Grandhi1995} extended these ideas to systems with maximum-power constraints. Yates~\cite{Yates1995} then unified them under the notion of a standard interference function, whose positivity, monotonicity, and scalability properties guarantee the existence and convergence of the associated fixed-point iteration under mild feasibility conditions. Later work generalized this to two-sided scalable functions~\cite{Sung2005} and to the interference calculus of Boche and Schubert~\cite{BocheSchubert2008}; Schubert and Boche~\cite{SchubertBoche2004} established the corresponding uplink-downlink SINR-balancing duality, and Chiang \emph{et al.}~\cite{Chiang2008} survey the broader field. These results predate cell-free massive MIMO, but they supply the theory used to analyze any iterative distributed power-allocation scheme, and they are directly relevant once the goal is to replace a centralized optimization by local updates, which is exactly the substitution this paper makes for the second stage of its own algorithm.
Power allocation itself draws on a much older theory of distributed power control in interference-limited networks. Foschini and Miljanic~\cite{FoschiniMiljanic1993} introduced a distributed target-SINR algorithm in which each transmitter updates its power by the ratio between its target and its measured SINR, and Zander~\cite{Zander1992,Zander1992distributed} formulated distributed SINR balancing as an eigenvalue problem with iterative balancing procedures to solve it. Grandhi, Zander, and Yates~\cite{Grandhi1995} extended these ideas to systems with maximum-power constraints. Yates~\cite{Yates1995} then unified them under the notion of a standard interference function, whose positivity, monotonicity, and scalability properties guarantee uniqueness and convergence of the associated fixed-point iteration when a feasible fixed point exists. Later work introduced two-sided scalable functions~\cite{Sung2005} and characterized convex, concave, and log-convex interference functions~\cite{BocheSchubert2008}. Schubert and Boche~\cite{SchubertBoche2004} established uplink-downlink SINR-balancing duality under a total-power constraint and channel and noise assumptions. Chiang \emph{et al.}~\cite{Chiang2008} survey the broader field. Even though all these publications predate CF-mMIMO, they supply the necessary theoretical basis for iterative schemes whose interference mappings satisfy certain assumptions. In our method, this connection applies to the fixed-direction scaling step but the subsequent per-AP renormalization lies outside the classical framework.

%Applying these ideas to cell-free networks produced increasingly low-complexity power-control schemes. Beyond the centralized SOCP solutions of Ngo \emph{et al.}~\cite{Ngo2017} and Nayebi \emph{et al.}~\cite{Nayebi2017}, Bashar \emph{et al.}~\cite{Bashar2019} treated the uplink max-min SINR problem, and Chakraborty \emph{et al.}~\cite{Chakraborty2019,Chakraborty2021} developed lower-complexity centralized and distributed max-min algorithms from fixed-point and fractional-programming reformulations; such methods matter for scalability because they replace one monolithic optimization by iterative steps that can be computed more locally. Nikbakht \emph{et al.}~\cite{NikbakhtLozano2020} proposed FPC for cell-free networks, a computationally free alternative to solving the max-min problem outright; it is the local heuristic we use as the first stage of the proposed method and as its zero-exchange baseline. This line of work no longer asks only how to obtain the optimal allocation, but how to obtain a sufficiently good one while bounding the computation and signaling the network must spend to get it.
Applying these ideas to CF-mMIMO networks produced increasingly low-complexity power-control schemes. Beyond the centralized max-min solutions of Ngo \emph{et al.}~\cite{Ngo2017} and Nayebi \emph{et al.}~\cite{Nayebi2017}, Bashar \emph{et al.}~\cite{Bashar2019} tackled the uplink max-min SINR problem, while Chakraborty \emph{et al.}~\cite{Chakraborty2019,Chakraborty2021} developed lower-complexity centralized and distributed max-min methods based on learning, fractional programming, and the alternating direction method of multipliers (ADMM). Such approaches matter for scalability because they reduce reliance on monolithic network-wide optimization. Nikbakht \emph{et al.}~\cite{NikbakhtLozano2020} proposed FPC for CF-mMIMO networks, a closed-form, low-complexity alternative to solving the max-min problem directly. This has inspired the local heuristic used as the first stage of our proposed method, as well as its zero-exchange baseline. Along this line of approach to the problem, one is no longer concerned exclusively with how to obtain the optimal allocation, but also with how to obtain a sufficiently good one while bounding the computation and signaling the network must spend while at it.

%The scalability problem has more recently been pushed from AP-UE clustering to architectures in which the APs themselves are split across multiple processing units. Li \emph{et al.}~\cite{Li2022} and Shin \emph{et al.}~\cite{Shin2024} studied the feasibility and organization of multi-CPU systems and the AP-CPU assignment problem, and Ikami \emph{et al.}~\cite{Ikami2023} considered inter-CPU cooperation for user-centric clustering, which brings additional coordination once a serving cluster spans more than one processing domain. Related distributed-processing constraints have been treated through cooperative uplink detection under limited backhaul~\cite{Ndimumahoro2025}, joint mmWave fronthaul and backhaul design~\cite{Li2025}, and cluster-wise processing under fronthaul awareness~\cite{Mobini2025}. Dividing the network among several CPUs improves implementation scalability, but it introduces a coordination cost of its own: information that a single centralized processor would hold implicitly must now be exchanged between CPUs explicitly.
The scalability problem has more recently been morphed into a variant that not only considers AP-UE clusters but also architectures in which the set of APs is itself split over multiple CPUs. Li \emph{et al.}~\cite{Li2022} and Shin \emph{et al.}~\cite{Shin2024} studied the organization and signaling of multi-CPU systems with predetermined AP-CPU assignments, while Ikami \emph{et al.}~\cite{Ikami2023} considered inter-CPU cooperation for interference suppression and cluster management in user-centric networks, which brings in the need for additional coordination once a serving AP cluster spans more than one processing domain. Related distributed-processing constraints have been treated through cooperative uplink detection under limited backhaul~\cite{Ndimumahoro2025}, joint mmWave fronthaul and backhaul design~\cite{Li2025}, and cluster-wise processing under fronthaul awareness~\cite{Mobini2025}. Dividing the network between several CPUs improves implementation scalability but introduces a coordination cost of its own: information that a single centralized processor would hold implicitly, essentially at no cost, must now be exchanged between CPUs explicitly.

The same difficulty resurfaces in distributed precoding and resource allocation whenever the CPUs do not share identical channel information. Miretti \emph{et al.}~\cite{Miretti2022} studied distributed precoding under heterogeneous CSI, and Demir \emph{et al.}~\cite{Demir2023_ORAN}, together with Ranjbar \emph{et al.}~\cite{Ranjbar2022}, addressed broader aspects of distributed orchestration and resource management. A parallel line of work replaces the iterative optimization altogether with a pretrained model~\cite{Zaher2021,Zaher2022,Rajapaksha2023,Li2022_HGNN,Liu2024,Wang2025,Hao2024}, which can lower online computational cost. Importantly, these works target a different question than the one asked here, since they approximate the mapping from network observations to power decisions rather than characterizing the minimum amount of information that distributed processors must actually exchange.

%Closest to the present problem is the CPU-cooperative power-control framework of Kim \emph{et al.}~\cite{Kim2023_revisting,Kim2024}, which spans cooperation levels from richer information exchange down to schemes that rely mainly on large-scale channel statistics and feasibility bits. Their results make the underlying trade-off explicit: cutting the exchanged information improves scalability, but it can also stop the CPUs from reproducing what a fully centralized optimizer would have decided. That trade-off is felt most acutely under max-min fairness, precisely because the objective is set by the worst-served UE and therefore couples the power decisions of every CPU in the network.
Closest to the problem we study is the CPU-cooperative power-control framework of Kim \emph{et al.}~\cite{Kim2023_revisting,Kim2024}, which spans cooperation levels from richer instantaneous information exchange down to schemes that rely mainly on non-instantaneous large-scale channel statistics and locally estimated policies. Their results make the underlying trade-off explicit: curtailing the amount of exchanged information improves scalability but can also prevent the CPUs from reproducing what a fully centralized optimizer would have obtained. This trade-off is felt most acutely under max-min fairness, precisely because in this case the objective is set by the worst-served UE and therefore introduces a coupling between the power decisions of all CPUs in the network.

%This paper isolates a more specific question: what information must CPUs exchange to evaluate the exact instantaneous network-wide SINR when the APs themselves are split across multiple processing units? Schemes built on large-scale statistics, local feasibility bits, or learned approximations~\cite{Kim2023_revisting,Kim2024,Zaher2021,Zaher2022} answer it by giving up exactness, while full CSI sharing answers it by giving up scalability. We instead work with the instantaneous effective channels of fixed precoders and decompose the global SINR into additive local contributions, so that each CPU computes the coherent signal and interference amplitudes generated by its own APs and only these local amplitude aggregates are exchanged; the resulting interface is sized by the number of UEs rather than by the number of APs, placing it between the two extremes above. Section~\ref{sec:dsinr} does not stop at proposing this interface as a heuristic: it proves the interface sufficient for exact SINR reconstruction and shows that, within the class of continuous, memoryless, non-interactive protocols, its size cannot be reduced.
This paper focuses on a much more specific question: what information must CPUs exchange in order to evaluate the exact instantaneous network-wide SINR induced by the available effective-channel tensor when the set of APs is itself split across multiple CPUs? Schemes based on non-instantaneous large-scale statistics or learned approximations~\cite{Kim2023_revisting,Kim2024,Zaher2021,Zaher2022} reduce instantaneous information exchange without targeting the same effective-channel reconstruction considered here, whereas full CSI sharing incurs substantially greater communication overhead. We instead work with the instantaneous effective channels of fixed precoders and decompose the global SINR into additive local contributions, so that each CPU computes the coherent signal and interference amplitudes generated by its own APs and only these local amplitude aggregates are exchanged. At each CPU, let \emph{interface} refer to the total amount of data it sends to all other CPUs during a data exchange. It thus follows that a CPU's interface is sized as a function of the number of UEs rather than the number of APs, placing our approach between the two schemes above. Section~\ref{subsec:interface} shows that this interface's size is sufficient for the exact reconstruction of the global SINR and that, under the reachability assumptions of Theorem~\ref{thm:interface}, it is also necessary: no smaller interface will do within the class of continuous, memoryless, one-shot protocols.

\section{System Model}
\label{sec:sys}

\subsection{Network Architecture}

We consider a scalable CF-mMIMO network comprising $L$ APs, each equipped with $N$ antennas, jointly serving $K$ single-antenna UEs over the same time-frequency resource. Thus, the total number of transmission antennas in the APs is $M=LN$. We use $\mathcal{L}$ to denote the set of all APs and $\mathcal{K}$ to denote the set of all UEs. The network is coordinated by $U$ CPUs and the APs are partitioned between them. The set of all CPUs is denoted by $\mathcal{U}$. Assuming identical computational capabilities across all CPUs, each CPU is responsible for approximately the same number of APs, without loss of generality.
%The set of APs assigned to CPU $u$ is denoted by $\mathcal{L}_u$. Since each AP is connected to exactly one CPU, these sets are seen to constitute a partition of the set of all APs. That is, every AP is in exactly one of the $\mathcal{L}u$ sets, which are themselves pairwise disjoint.
%\[
%\mathcal{L}_u\cap\mathcal{L}_{u'}=\emptyset,
%\quad
%\forall u\neq u'.
%\]
The AP-UE associations, along with the partitioning of APs between CPUs, are represented by a binary tensor
$\mathbf{D}\in\{0,1\}^{L\times K\times U}$. Letting $\mathcal{L}_u$ denote the set of APs assigned to CPU $u$, the elements of $\mathbf{D}$ are defined as
\begin{equation}
d_{l,k,u}
=
\begin{cases}
1, & \text{if AP }l\in\mathcal{L}_u\text{ serves UE }k,\\
0, & \text{otherwise}.
\end{cases}
\end{equation}
This type of association tensor extends the conventional dynamic cooperation clustering (DCC) framework in~\cite{Bjornson2020} by explicitly incorporating the AP-CPU assignment in addition to the AP-UE association. Several scalable AP-UE association methods can be employed to construct $\mathbf{D}$ without compromising the scalability of the overall system~\cite{gois2026}.
Once these associations have been established, the CPU dimension can be removed by flattening $\mathbf{D}$ to yield
$\mathbf{D}^{\mathrm{flat}}\in\{0,1\}^{L\times K}$, of elements
\begin{equation}
d^{\mathrm{flat}}_{l,k}
=
\max_{u\in\mathcal{U}} d_{l,k,u}.
\end{equation}
Clearly, UE $k$ is served by AP $l$ if and only if
\begin{equation}
d^{\mathrm{flat}}_{l,k}=1.
\end{equation}
Henceforth, we let $\mathcal{K}_l$ denote the set of UEs served by AP $l$.
%\begin{equation}
%\mathcal{D}_l
%=
%\left\{
%k\in\{1,\ldots,K\}:
%d^{\mathrm{flat}}_{l,k}=1
%\right\}.
%\end{equation}

\subsection{Downlink Transmission Model}

The channel between AP $l$ and UE $k$ is denoted by
$\mathbf{h}_{lk}\in\mathbb{C}^{N}$ and follows a correlated Rayleigh fading model, i.e.,
\begin{equation}
\mathbf{h}_{lk}\sim\mathcal{CN}
\left(
\mathbf{0},
\mathbf{R}_{lk}
\right),
\end{equation}
where the channel covariance matrix is given by
\begin{equation}
\mathbf{R}_{lk}
=
\beta_{lk}\mathbf{R}(\varphi_{lk}).
\end{equation}
In this expression, $\beta_{lk}$ denotes the LSFC given by the three-slope path-loss model with log-normal shadowing~\cite{Bjornson2020}, which captures both path-loss and shadowing effects. In turn,
$\mathbf{R}(\varphi_{lk})\in\mathbb{C}^{N\times N}$
models the spatial correlation among AP $l$'s $N$ antennas according to the local scattering model $\varphi_{lk}$, as proposed in~\cite{Demir2021}, where the correlation structure depends on the angular distribution of the incoming multipath components.

Each AP $l$ estimates the channels of the UEs belonging to $\mathcal{K}_l$ using MMSE estimation from $\tau_\mathrm{p}$ uplink pilot symbols within a coherence block of $\tau_\mathrm{c}$ channel uses. For UE $k\in\mathcal{K}_l$, this estimate is denoted by $\hat{\mathbf{h}}_{lk}$ and the covariance of the estimation error $\mathbf{h}_{lk}-\hat{\mathbf{h}}_{lk}$ is denoted by $\mathbf{C}_{lk}$. The uplink power of UE $k$ is denoted by $p_k$. Based on the local channel estimates, each AP constructs a unit-norm linear precoder $\mathbf{w}_{lk}\in\mathbb{C}^{N}$ for each $k\in\mathcal{K}_l$.

For the subsequent power-allocation formulation, we parameterize the transmission amplitudes directly through the nonnegative matrix
$\boldsymbol{\mu}\in\mathbb{R}_{+}^{L\times K}$, where $\mu_{l,k}$ is the transmission amplitude to UE $k$ assigned by AP $l$. The transmitted signal from AP $l$ is therefore given by
\begin{equation}
\mathbf{x}_l
=
\sum_{k\in\mathcal{K}_l}
\mu_{l,k}\mathbf{w}_{lk}s_k,
\label{eq:transmitted_signal}
\end{equation}
where $s_k$ is the information symbol intended for UE $k$, satisfying
\begin{equation}
\mathbb{E}\{|s_k|^2\}=1.
\end{equation}
Since the precoding vectors are normalized according to
\begin{equation}
\|\mathbf{w}_{lk}\|^2=1,
\end{equation}
the transmission power associated with the signal intended for UE $k$ is $\mu_{l,k}^2$. Hence, the per-AP transmission power constraint is
\begin{equation}
\sum_{k\in\mathcal{K}_l}
\mu_{l,k}^{2}
\leq
P_{\max},
\label{eq:power_constraint_model}
\end{equation}
where $P_{\max}$ is the maximum transmission power available at each AP $l$.

The received signal at UE $k$ is
\begin{equation}
y_k
=
\sum_{l=1}^{L}
\mathbf{h}_{lk}^{H}\mathbf{x}_l+n_k,
\end{equation}
where
\begin{equation}
n_k\sim\mathcal{CN}(0,\sigma^2),
\end{equation}
of total power $\sigma^2$ for any $k$, is the additive white Gaussian noise at UE $k$. By Eq.~\eqref{eq:transmitted_signal}, we have
\begin{equation}
y_k
=
\sum_{l=1}^{L}
\sum_{i\in\mathcal{K}_l}
\mu_{l,i}
\mathbf{h}_{lk}^{H}
\mathbf{w}_{li}s_i
+
n_k.
\end{equation}

Different precoders can be used, balancing the trade-off between the computational complexity for calculating the precoding vectors, interference suppression, and scalability.

\subsection{Linear Precoding}\label{subsec:linear_precoding}

Based on the local MMSE channel estimates, each AP $l$ computes one normalized precoding vector for each UE belonging to its serving set $\mathcal{K}_l$. The transmitted signal in Eq.~\eqref{eq:transmitted_signal} is obtained by weighting each precoding vector according to the allocated transmission amplitude. Four linear precoders are considered here: maximum ratio (MR), local regularized zero-forcing (LRZF), local partial MMSE (LP-MMSE), and partial MMSE (P-MMSE)~\cite{Bjornson2020}.
These linear precoders were selected for their suitability to scalable CF-mMIMO architectures. They differ from one another mainly in the amount of CSI required to compute the beamforming directions, which immediately impacts their computational complexity, as well as signaling overhead and scalability.

Let $\mathbf{w}_{lk}^\mathrm{MR}$ denote the normalized precoding vector $\mathbf{w}_{lk}$ in the case of MR. Vector $\mathbf{w}_{lk}^\mathrm{MR}$ is the lowest-complexity precoder, computed independently at each AP using only the estimated channel of the intended UE. It is given by
\begin{equation}
\mathbf{w}_{lk}^{\mathrm{MR}}= \frac{\hat{\mathbf{h}}_{lk}}
{\|\hat{\mathbf{h}}_{lk}\|}.
\end{equation}
Since no matrix inversion is required and only local CSI is employed, MR is fully distributed and inherently scalable. However, it does not explicitly suppress multiuser interference, relying exclusively on favorable MIMO effects to separate UEs.

The LRZF precoder extends the MR approach by concomitantly exploiting the estimated channels of all UEs served by the same AP. Denoting by $\hat{\mathbf{H}}_l\in\mathbb{C}^{N\times|\mathcal{K}_l|}$ the local channel estimate matrix for AP $l$, and for $\lambda=|\mathcal{K}_l|\sigma^2/P_{\max}$~\cite{Peel2005}, LRZF is given by
\begin{equation}
\mathbf{W}_l^{\mathrm{LRZF}} = \hat{\mathbf{H}}_l \left(
\hat{\mathbf{H}}_l^{H} \hat{\mathbf{H}}_l + \lambda\mathbf{I}\right)^{-1},
\end{equation}
followed by column normalization. Because the inversion is performed only over the local serving set, the computational complexity depends exclusively on $|\mathcal{K}_l|$, rather than on the total number of APs or UEs in the network. Consequently, LRZF preserves the scalability of distributed CF-mMIMO implementations while providing improved interference suppression compared to MR.

The LP-MMSE precoder also relies exclusively on locally available CSI, but incorporates the noise statistics and the covariance of the locally served users into the beamforming design. Consequently, LP-MMSE can be interpreted as a local approximation of the centralized MMSE solution, achieving a better balance between desired signal enhancement and interference suppression than LRZF. Since all calculations remain local to each AP, its computational complexity scales only with the size of the local cluster, preserving the distributed nature of the architecture.

% O P-MMSE deu resultados um pouco melhores do que o IP-MMSE no cenário. Troquei toda a implementação.
%Finally, the IP-MMSE precoder extends the partial-MMSE principle by incorporating additional channel information beyond the local serving set. Rather than relying exclusively on locally served UEs, IP-MMSE exploits partial network information to better approximate the fully centralized MMSE beamformer while avoiding the prohibitive complexity associated with global CSI acquisition. This additional information enables more accurate suppression of inter-user interference and generally provides the highest SE among the scalable precoders considered in this work. Nevertheless, the larger matrices involved in the inversion and the need for additional statistical information introduce higher computational complexity and coordination overhead, making IP-MMSE less scalable than MR, LRZF, and LP-MMSE.

Finally, the P-MMSE precoder~\cite{Bjornson2020} coordinates the interference suppression of all APs serving a given UE. We denote by $\mathcal{L}_k$ the set of APs serving UE $k$, and by $\mathcal{S}_k$ the set of UEs served by at least one AP in $\mathcal{L}_k$. Defining P-MMSE depends on the vector
$\mathbf{v}_k^\mathrm{P\text{-}MMSE}\in\mathbb{C}^{M}$, given by

 \begin{equation} \mathbf{v}_k^{\mathrm{P\text{-}MMSE}}=p_k\Bigl(\sum_{i\in\mathcal{S}_k}p_i\mathbf{D}_k\hat{\mathbf{h}}_i\hat{\mathbf{h}}_i^{H}\mathbf{D}_k+\mathbf{Z}_k\Bigr)^{\dagger}\mathbf{D}_k\hat{\mathbf{h}}_k,
 \end{equation}

where
\begin{equation}
\mathbf{Z}_k=\mathbf{D}_k\Bigl(\sum_{i\in\mathcal{S}_k}p_i\mathbf{C}_i+\sigma^2\mathbf{I}\Bigr)\mathbf{D}_k.
\label{eq:pmmse}
\end{equation}
In these expressions, $\hat{\mathbf{h}}_i\in\mathbb{C}^{M}$ stacks the estimates of UE $i$ at all APs, the binary matrix $\mathbf{D}_k\in\{0,1\}^{M\times M}$ selects the antennas of the APs in $\mathcal{L}_k$, and $\mathbf{C}_i$ is block diagonal with block $\mathbf{C}_{i,l}\in\mathbb{C}^{N\times N}$ for AP $l$. Normalizing each length-$N$ block of $\mathbf{v}_k^{\mathrm{P\text{-}MMSE}}$ to unit norm yields the desired P-MMSE, henceforth denoted by
$\mathbf{w}_k^{\mathrm{P\text{-}MMSE}}$. This cluster-level processing provides the strongest interference suppression among the considered precoders, but requires the channel estimates of all APs of the cluster and a larger matrix inversion, which makes P-MMSE less scalable than MR, LRZF, and LP-MMSE.

Overall, these four precoders span different operating points between computational complexity and interference suppression. MR offers the lowest complexity and highest scalability, LRZF introduces local interference suppression with a modest computational increase, LP-MMSE further improves performance while remaining fully distributed, whereas P-MMSE provides the closest approximation to centralized MMSE beamforming among the considered scalable implementations.

\section{Max-Min Power Allocation}
\label{sec:power}
The proposed max-min power allocation scheme aims to maximize the minimum downlink SINR among all UEs while preserving the distributed properties of the multi-CPU CF-mMIMO architecture. Despite the benefits of distributed processing provided by that architecture, performing max-min downlink power allocation may require sharing global channel information between CPUs. This can increase service latency and negate some of the advantages of multiple CPUs. The problem is particularly challenging because each CPU has access only to the CSI of the APs under its control, whereas the serving clusters may span multiple CPUs. Consequently, the direct evaluation of the network-wide SINR becomes nontrivial, requiring a distributed representation.

Assuming that the precoding vectors have already been computed and remain fixed during the power-allocation procedure, the interaction between APs and UEs is completely characterized by the effective channel tensor
$\mathbf{G}\in\mathbb{C}^{L\times K\times K}$. The element of $\mathbf{G}$ corresponding to the effective channel observed by UE $k$ when AP $l$ transmits an information symbol intended for UE $k'\neq k$ is
\begin{equation}
g_{l,k,k'}
=
\mathbf{h}_{lk}^{H}\mathbf{w}_{lk'}.
\label{eq:g_true}
\end{equation}
The diagonal elements $g_{l,k,k}$ represent useful signal components, whereas the off-diagonal elements $g_{l,k,k'}$ represent inter-user interference generated by transmissions intended for other UEs.

Using the power-amplitude allocation matrix $\boldsymbol{\mu}\in\Rset_{+}^{L\times K}$,
the coherent amplitude received by UE $k$ due to a transmission intended for UE $k'\neq k$ can be expressed as
\begin{equation}
A_{k,k'}(\boldsymbol{\mu})
=
\sum_{l=1}^{L}
\mu_{l,k'}g_{l,k,k'},
\label{eq:amplitude_global}
\end{equation}
which yields the downlink SINR of UE $k$ directly:
\begin{equation}
\mathrm{SINR}_k(\boldsymbol{\mu})
=
\frac{
\left|A_{k,k}(\boldsymbol{\mu})\right|^2
}{
\sum_{{i\in\mathcal{K}\setminus\{k\}}}^{K}
\left|A_{k,i}(\boldsymbol{\mu})\right|^2
+
\sigma^2
}.
\label{eq:sinr_global}
\end{equation}

The exact computation of Eq.~\eqref{eq:sinr_global} requires knowledge of the contributions from all APs in the network. However, the APs are partitioned between multiple CPUs, and each CPU has access only to its local subset of APs. Therefore, the global amplitudes in Eq.~\eqref{eq:amplitude_global} cannot be computed exclusively from locally available information. To address this issue, the global amplitudes can be decomposed into additive local contributions. For the set $\mathcal{L}_u$ of APs controlled by CPU $u$, the corresponding local amplitude is defined as
\begin{equation}
A_{k,k'}^{(u)}(\boldsymbol{\mu}) = \sum_{l\in\mathcal{L}_u} \mu_{l,k'}g_{l,k,k'}.
\label{eq:amplitude_local}
\end{equation}
By aggregating the local contributions from all CPUs, the amplitude of any effective channel tensor $\mathbf{G}$ can be reconstructed exactly from the CPU-specific amplitudes in Eq.~\eqref{eq:amplitude_local}, that is,
\begin{equation}
A_{k,k'}(\boldsymbol{\mu})= \sum_{u\in\mathcal{U}} A_{k,k'}^{(u)}(\boldsymbol{\mu}).
\label{eq:amplitude_reconstruction}
\end{equation}

Thus, the exact SINR in Eq.~\eqref{eq:sinr_global} can be recovered for each UE $k$ without exchanging the complete CSI between CPUs or centralizing the entire computation at a single CPU. Instead, each CPU communicates only its local amplitude contributions, yielding a signaling overhead that scales with the number of UEs rather than with the number of APs. We refer to Eq.~\eqref{eq:sinr_global} as the \emph{true SINR}, since it assumes that the global amplitude matrix $\mathbf{A}(\boldsymbol{\mu})$, of elements as in Eq.~\eqref{eq:amplitude_global}, is directly available. In a multi-CPU architecture, however, this matrix is not locally available at any individual CPU. Consequently, the SINR must be reconstructed from information exchanged between the CPUs. We call the resulting quantity
the \emph{reconstructed SINR} and denote it by $\widehat{\operatorname{SINR}}_k(\boldsymbol{\mu})$, which can be computed using the information exchanged through the various CPUs.

To finalize, recall that no CPU can evaluate the true tensor $\mathbf{G}$ that
gives rise to Eq.~\eqref{eq:g_true}. Instead, each AP $l$ can only hold channel estimates for the UEs it serves, so the effective channel available for the distributed computation is
\begin{equation}
\hat{g}_{l,k,k'}=
\begin{cases}
\hat{\mathbf{h}}_{lk}^{H}\mathbf{w}_{lk'}, & k\in\mathcal{K}_l,\\
0, & k\notin\mathcal{K}_l.
\end{cases}
\label{eq:effective_channel_hat}
\end{equation}
Substituting $\hat{g}_{l,k,k'}$ for $g_{l,k,k'}$ in Eq.~\eqref{eq:amplitude_local} allows each CPU to compute the local amplitudes $\hat{A}^{(u)}_{k,k'}(\boldsymbol{\mu})=\sum_{l\in\mathcal{L}_u}\mu_{l,k'}\hat{g}_{l,k,k'}$ and the available amplitude matrix is

\begin{equation}
 \widehat{\mathbf{A}}(\boldsymbol{\mu})=\sum_{u\in\mathcal{U}}\widehat{\mathbf{A}}^{(u)}(\boldsymbol{\mu}). \label{eq:hat_A}
\end{equation}

The objective of the distributed reconstruction is to ensure that
\begin{equation}
\widehat{\operatorname{SINR}}_k(\boldsymbol{\mu})
=
\frac{
\bigl|\hat{A}_{k,k}(\boldsymbol{\mu})\bigr|^2
}{
\sum_{{i\in\mathcal{K}\setminus\{k\}}}^{K}
\bigl|\hat{A}_{k,i}(\boldsymbol{\mu})\bigr|^2
+
\sigma^2
}
\label{eq:sinr_exact_reconstruction}
\end{equation}
is obtained exactly by every CPU for every feasible power-amplitude allocation $\boldsymbol{\mu}$, as if a single CPU had access to all local amplitudes. Theorem~\ref{thm:interface} shows that the sum of the local amplitudes achieves this without exchanging per-AP channel estimates. Note, however, that the reconstructed SINR differs from the true SINR: besides using estimates in place of channels, it omits the interference that AP $l$ causes to the UEs it does not serve. This omission does not vanish with perfect estimation, and Section~\ref{subsec:convergence_results} shows that it makes $\widehat{\operatorname{SINR}}_k$ optimistic. For this reason, in our computational experiments the performance is always reported, making use of the true SINR, as the minimum SE given by
\begin{equation}
\SE_{\min}(\boldsymbol{\mu})=\kappa\,\min_{k\in\mathcal{K}}\log_2\bigl(1+\SINR_k(\boldsymbol{\mu})\bigr),
\end{equation}
where the pre-log
\begin{equation}
\kappa=\frac{\tau_\mathrm{c}-\tau_\mathrm{p}}{\tau_\mathrm{c}}
\label{eq:se_min}
\end{equation}
accounts for pilot overhead.

\subsection{Problem Formulation}
The power-allocation problem seeks to maximize the minimum SINR across all UEs subject to the per-AP transmission-power constraints and the AP-UE associations specified by $\mathbf{D}^{\mathrm{flat}}$. The corresponding feasible set is defined as
\begin{equation}
\mathcal{M}
=
\biggl\{
\boldsymbol{\mu} \in \Rset^{L\times K}_+:
\;
\sum_{k\in\mathcal{K}}
\mu_{l,k}^{2}
\leq
P_{\max},
\,
\forall l\in\mathcal{L};
\;\;
\mu_{l,k}=0\text{ if }d_{l,k}^{\mathrm{flat}}=0,
\,
\forall l\in\mathcal{L};
\,
\forall k\in\mathcal{K}
\biggr\}.
\label{eq:feasible_set}
\end{equation}
% \begin{equation}
% \mathcal{M}
% =
% \Bigg\{
% \boldsymbol{\mu}\geq0:
% \sum_{k=1}^{K}
% \mu_{l,k}^{2}
% \leq
% P_{\max},
% \quad
% \forall l\in\{1,\ldots,L\},
% \;
% \boldsymbol{\mu}\odot
% \left(
% \mathbf{1}-\mathbf{D}_{\mathrm{flat}}
% \right)
% =
% \mathbf{0}
% \Bigg\}.
% \label{eq:feasible_set}
% \end{equation}
The constraints in $\mathcal{M}$ guarantee that the transmitted power of each AP will not exceed the maximum power available to it, and that power will be allocated only to AP-UE pairs belonging to the serving clusters.

The objective here is to maximize the minimum SINR across all UEs.
%So, since the SE is a monotonically increasing function of the SINR, this is equivalent to maximizing the minimum SE.
Introducing the auxiliary variable $\gamma$ to represent this minimum SINR, the max-min problem can be formulated as
\begin{equation}
\begin{aligned}
\max_{\boldsymbol{\mu},\gamma}\quad
& \gamma\\
\text{s.t.}
\quad
& \mathrm{SINR}_k(\boldsymbol{\mu}) \geq \gamma,
\quad
\forall k\in\mathcal{K},\\
& \boldsymbol{\mu}\in\mathcal{M}.
\end{aligned}
\label{eq:maxmin_epigraph}
\end{equation}
Letting $\gamma=\gamma^*$ and $\boldsymbol{\mu}=\boldsymbol{\mu}^*$ at the optimum, we have
\begin{equation}
\gamma^*
=
\min_{k\in\mathcal{K}}
\mathrm{SINR}_k(\boldsymbol{\mu}^*),
\end{equation}
that is, $\gamma^*$ is the minimum SINR achieved across all UEs.

\subsection{The Amplitude Aggregate is a Sufficient Interface}
\label{subsec:interface}

%Throughout, the \emph{interface} of a CPU, in other words, its \emph{inter-CPU message}, denotes the data it sends to the other CPUs in one exchange. 
The local amplitude aggregate, used as the inter-CPU message, is sufficient for the exact reconstruction of every coherent signal and interference amplitude available from the CPUs' CSI. It can also be stated that this is the minimum information possible for the fact in question. Specifically, it is possible to demonstrate that any correct (memoryless) non-interactive protocol must preserve the complete local aggregate. 

For the precoders considered here, the diagonal of every local aggregate is real (Lemma~\ref{lem:selfgain} and Remark~\ref{rem:pa}), so the aggregates lie in the real subspace $\mathcal{V}=\{\mathbf{A}\in\mathbb{C}^{K\times K}:\;\operatorname{Im}A_{k,k}=0,\,\forall k\in\mathcal{K}\}$, of dimension $2K^2-K$. Let $\Phi:\mathbb{C}^{K\times K}\rightarrow\Rset^K$ denote the SINR map, with $k$th component given by 
\begin{equation}
\Phi_k(\mathbf{A}) = \frac{|A_{k,k}|^2} {\sum_{i\in\mathcal{K}\setminus\{k\}}|A_{k,i}|^2+\sigma^2}.
\label{eq:sinr_map}
\end{equation}
Given this mapping, one can formulate the following lemma to establish the separation property, which demonstrates that the amplitudes cannot be compressed without losing information necessary for exact SINR reconstruction.

\begin{lemma}[No fixed nonzero shift of the amplitudes preserves the SINRs]%[Translates of the SINR map separate points]
\label{lem:separation}
Let $K\geq 2$, $\sigma^2>0$, $\boldsymbol{\Delta}\in\mathcal{V}$, and $k\in\mathcal{K}$. If $\Phi_k(\mathbf{A}+\boldsymbol{\Delta}) = \Phi_k(\mathbf{A})$ for all $\mathbf{A}$ in some nonempty open subset of $\mathcal{V}$, then $\boldsymbol{\Delta}=\mathbf{0}$.
\end{lemma}

\begin{proof}
Suppose that $\Phi_k(\mathbf{A}+\boldsymbol{\Delta}) = \Phi_k(\mathbf{A})$ on an open set $\mathcal{W}\subseteq \mathcal{V}$. Considering that $\sigma^2>0$, the denominator in Eq.~\eqref{eq:sinr_map} is strictly positive, allowing us to write
\begin{equation}
|A_{k,k}+\Delta_{k,k}|^2 \biggl( \sum_{i\in\mathcal{K}\setminus\{k\}}|A_{k,i}|^2+\sigma^2 \biggr) = |A_{k,k}|^2 \biggl( \sum_{i\in\mathcal{K}\setminus\{k\}}|A_{k,i}+\Delta_{k,i}|^2+\sigma^2 \biggr).
\label{eq:separation_cross}
\end{equation}
% The difference between the two sides of Eq.~\eqref{eq:separation_cross} is a
% real polynomial in the $2K^2$ real coordinates of $\mathbf{A}$. Since it
% vanishes on the open set $\mathcal{W}$, the polynomial identity theorem
% implies that it vanishes identically.
Letting $P_k(\mathbf{A})=\Phi_k(\mathbf{A}+\boldsymbol{\Delta})-\Phi_k(\mathbf{A})$, and using
\begin{equation}
|x+\delta|^2 = |x|^2 + 2\operatorname{Re}(x^*\delta) + |\delta|^2
\end{equation}
for $x,\delta\in\mathbb{C}$, we obtain
\begin{equation} P_k(\mathbf{A}) = |A_{k,k}|^2 \sum_{i\in\mathcal{K}\setminus\{k\}} \left[2\operatorname{Re}(A_{k,i}^*\Delta_{k,i}) + |\Delta_{k,i}|^2 \right] - \left[ 2\operatorname{Re}(A_{k,k}^*\Delta_{k,k}) + |\Delta_{k,k}|^2 \right] \biggl( \sum_{i\in\mathcal{K}\setminus\{k\}}|A_{k,i}|^2+\sigma^2 \biggr).
\label{eq:separation_polynomial}
\end{equation}

Since $P_k(\mathbf{A})=0$ for every $\mathbf{A}\in\mathcal{W}$ and $P_k$ is a real polynomial in the $2K^2-K$ reals of $\mathbf{A}$, the identity theorem for real analytic
functions~\cite{KrantzParks2002} implies that $P_k(\mathbf{A})\equiv 0$.
If we look at the terms where $i\neq k$, we can see that some are quadratic in $A_{k,k}$ and linear in $A_{k,i}$, of the form $ 2|A_{k,k}|^2 \operatorname{Re}(A_{k,i}^*\Delta_{k,i})$.
These terms cannot be canceled by any other term in Eq.~\eqref{eq:separation_polynomial}, and
since $P_k(\mathbf{A})\equiv 0$, they must vanish for all $i$. Hence, $\operatorname{Re}(A_{k,i}^*\Delta_{k,i})=0$ for all $A_{k,i}\in\mathbb{C}$, which implies $\Delta_{k,i}=0$, provided $i\neq k$.
Eliminating these contributions, Eq.~\eqref{eq:separation_polynomial} gets reduced to
\begin{equation}
P_k(\mathbf{A}) = -\left[ 2\operatorname{Re}(A_{k,k}^*\Delta_{k,k}) + |\Delta_{k,k}|^2 \right] \biggl( \sum_{i\in\mathcal{K}\setminus\{k\}}|A_{k,i}|^2+\sigma^2 \biggr) \equiv 0,
\end{equation}
where the second factor is strictly positive for every
$\mathbf{A}$, owing to the positivity of $\sigma^2$. This implies
\begin{equation}
2\operatorname{Re}\left(A_{k,k}^*\Delta_{k,k}\right)
+|\Delta_{k,k}|^2 \equiv 0,
\end{equation}
which holds for every $A_{k,k}\in\mathbb{C}$, including $A_{k,k}=0$, and yields
\begin{equation}
\Delta_{k,k}=0.
\end{equation}
This is independent of $k$, so all diagonal entries of $\boldsymbol{\Delta}$ must also equal zero. Combining this with the fact that $\Delta_{k,i}=0$ for $i\neq k$, it follows that
\begin{equation}
\boldsymbol{\Delta}=\mathbf{0}.
\end{equation}
\end{proof}

 Lemma~\ref{lem:separation} establishes that no nonzero perturbation of the global amplitude matrix can remain indistinguishable from the original matrix through the SINR map over an open set. This does not imply that $\Phi(\cdot)$ is injective: $\Phi(\cdot)$ identifies many distinct matrices, since
$\Phi_k(\mathbf{A})$ depends only on $|A_{k,k}|^2$ and $\sum_{i\in\mathcal{K}\setminus\{k\}}|A_{k,i}|^2$. Indeed, since $\Phi(\cdot)$ maps the $2K^2$ real dimensions of $\mathbb{C}^{K \times K}$ into only $K$ reals, each level set $\Phi^{-1}(\mathbf{v})$, $\mathbf{v} \in \Rset^K$, is a $(2K^2-K)$-dimensional set. So, non-injectivity of $\Phi(\cdot)$ is unavoidable.
Rather, the lemma rules out a single, fixed nonzero perturbation $\boldsymbol{\Delta}$
that preserves the SINR map for every matrix in an open set. Thus, although different matrices may produce the same SINR at individual points,
no fixed nonzero translation of the amplitude space can preserve the SINR map uniformly over an open set. This separation property provides the key step for characterizing the information that must be preserved by any exact non-interactive interface. We can therefore state the following theorem, which
establishes both the sufficiency and the minimality of the local amplitude
aggregate.

% The lemma establishes that no nonzero perturbation of the global amplitude matrix can remain indistinguishable from the original matrix through the SINR map over an open set. This separation property provides the key step for characterizing the information that must be preserved by any exact one-shot interface. We can therefore state the following theorem, which establishes both the sufficiency and the minimality of the local amplitude aggregate.

\begin{theorem}[Sufficiency and minimality of the amplitude aggregate]
 \label{thm:interface}
 Assume that, for every CPU $u$, the reachable complementary aggregates $\sum_{v\in\mathcal{U}\setminus\{u\}}\mathbf{A}^{(v)}$ cover a nonempty open subset of $\mathcal{V}$ (reachability). Then the set of local
 amplitude aggregates $\{\mathbf{A}^{(u)}\}_{u\in\mathcal{U}}$ provides a sufficient and, under the
 continuity assumption below, dimensionally minimal representation for exact reconstruction of the SINR induced by the available tensor in Eq.~\eqref{eq:effective_channel_hat}. Specifically:
 \begin{enumerate}
 \item[(a)] \emph{(Sufficiency.)}
 The global amplitude matrix can be exactly reconstructed from the local aggregates according to Eq.~\eqref{eq:amplitude_reconstruction}.
 Consequently, substituting the reconstructed matrix into
 Eq.~\eqref{eq:sinr_map} yields 
 \begin{equation}
 \widehat{\mathrm{SINR}}_k
 =
 \Phi_k\bigl(\textstyle\sum_{u\in\mathcal{U}}\mathbf{A}^{(u)}\bigr),
 \quad
 \forall k\in\mathcal{K}.
 \end{equation}
 Thus, the local amplitude aggregates are sufficient for the exact reconstruction of the SINR in Eq.~\eqref{eq:sinr_exact_reconstruction}, though not the true SINR in Eq.~\eqref{eq:sinr_global}.

 \item[(b)] \emph{(Losslessness.)}
 No nonzero component of a local amplitude aggregate can be discarded while guaranteeing exact SINR
 reconstruction over an open set. More precisely, if $\mathbf{A'}^{(u)}$ exists for some CPU $u$ such that $\mathbf{A'}^{(u)}\neq\mathbf{A}^{(u)}$, then there exists a reachable complementary aggregate
 \begin{equation}
 \mathbf{C}
 =
 \sum_{v\in\mathcal{U}\setminus\{u\}}\mathbf{A}^{(v)}
 \end{equation}
 such that
 \begin{equation}
 \Phi(\mathbf{A'}^{(u)}+\mathbf{C})
 \neq
 \Phi(\mathbf{A}^{(u)}+\mathbf{C}).
 \end{equation}
 In the same way, any representation of $\mathbf{A}^{(u)}$ that reduces its dimensionality, such as the mapping $\Phi(\cdot)$, cannot serve as a substitute for the aggregate $\mathbf{A}^{(u)}$
 itself. No attempt to compress $\mathbf{A}^{(u)}$ into a lower-dimensional $\mathbf{A'}^{(u)}$ can guarantee the same reconstructed SINR. So the local aggregate $\mathbf{A}^{(u)}$ is, by itself, lossless.

\item[(c)] \emph{(Dimension.)}
 Suppose the local amplitude aggregate $\mathbf{A}^{(u)}$ admits a continuous,
 injective representation $f(\mathbf{A}^{(u)})\in\mathbb{R}^{d}$ on a nonempty open subset $O\subseteq\mathcal{V}$ of reachable aggregates. Then
 \begin{equation}
 d\geq 2K^2-K.
 \end{equation}
 Hence, the $K$ real diagonal and the $K(K-1)$ complex off-diagonal elements of the local amplitude aggregate,
 equivalent to $2K^2-K$ real dimensions, already form a dimensionally minimal
 representation: no continuous, injective encoding of $\mathbf{A}^{(u)}$ can use fewer
 real coordinates. In other words, it is not possible to construct the aggregate representation
 with fewer than $2K^2-K$ real elements, which is the bound the discussion below relies on.
 \end{enumerate}
 \end{theorem}

 \begin{proof}
 \ % explicit blank here!
 \begin{enumerate}
 \item[(a)] This follows immediately from substituting the reconstruction in Eq.~\eqref{eq:amplitude_reconstruction} into Eq.~\eqref{eq:sinr_map}, which yields $\widehat{\mathrm{SINR}}_k=\Phi_k(\sum_{u\in\mathcal{U}}\mathbf
 \mathbf{A}^{(u)})$ for each $k\in\mathcal{K}$.

 \item[(b)] Suppose, to the contrary, that $\Phi(\mathbf{A'}^{(u)}+\mathbf{C})=\Phi(\mathbf{A}^{(u)}+\mathbf{C})$ for every reachable complementary aggregate $\mathbf{C}$. Since such
 aggregates cover an open subset of $\mathcal{V}$, Lemma~\ref{lem:separation} applied with $\boldsymbol{\Delta}=\mathbf{A'}^{(u)}-\mathbf{A}^{(u)}$ forces
 $\mathbf{A'}^{(u)}=\mathbf{A}^{(u)}$, contradicting the hypothesis that $\mathbf{A'}^{(u)}\neq\mathbf{A}^{(u)}$. Thus, some reachable $\mathbf{C}$ must distinguish the two aggregates, as
 claimed.

 \item[(c)] By hypothesis, $f(\cdot)$ is a continuous injection of the open set $O\subseteq\mathcal{V}$ into $\mathbb{R}^{d}$. Identifying $\mathcal{V}$ with $\mathbb{R}^{2K^2-K}$ via the
 real diagonal and the real and imaginary parts of each off-diagonal entry, $O$ is a nonempty open subset of $\mathbb{R}^{2K^2-K}$. The invariance of domain theorem~\cite{Munkres2025}
 implies, as a consequence of invariance of dimension, that no continuous injective map exists from a nonempty open subset of $\mathbb{R}^{2K^2-K}$ into $\mathbb{R}^{d}$ when $d<2K^2-K$.
 \end{enumerate}
 \end{proof}

Theorem~\ref{thm:interface} completes the characterization of the information required for exact distributed SINR evaluation. We now turn back to the optimization problem and, in particular, investigate the structure of the SINR superlevel sets with respect to the transmission amplitudes $\boldsymbol{\mu}$. In other words, for a given target $\gamma$, we consider the set of amplitude allocations satisfying $\mathrm{SINR}_k(\boldsymbol{\mu})\geq\gamma$ for each UE $k$. This structure reveals when the max-min problem admits a quasi-convex formulation and, consequently, when its global optimum can be obtained through a sequence of tractable feasibility problems.

\subsection{Quasi-Concavity of the Max-Min Problem and the SOCP Benchmark}
\label{subsec:quasiconcavity}

A common assumption in max-min power-allocation problems for CF-mMIMO under a single-CPU architecture is that the resulting optimization can be transformed into a convex feasibility problem~\cite{Nayebi2017}. Most existing approaches exploit this property to obtain the max-min solution through convex optimization techniques, typically by solving a sequence of feasibility problems for different SINR targets. In the multi-CPU scenario considered here, the same property must be established to provide a valid centralized benchmark for the proposed distributed method and to determine whether the underlying max-min problem admits a tractable convex formulation. We now characterize the structure of the problem in Eq.~\eqref{eq:maxmin_epigraph} in the proposed amplitude domain. For a target $\gamma\ge0$, define the SINR superlevel set
\begin{equation}
\mathcal{S}(\gamma)=\bigl\{\boldsymbol{\mu}\in\mathcal{M}:\SINR_k(\boldsymbol{\mu})\ge\gamma,\ \forall k\in\mathcal{K}
\bigr\}.
\label{eq:sinr_superlevel}
\end{equation}

Although the problem in Eq.~\eqref{eq:maxmin_epigraph} is not a convex optimization problem in its original form, it can be solved through a sequence of convex feasibility problems if the superlevel sets $\mathcal{S}(\gamma)$ are convex. Therefore, the max-min problem can also be described through a sequence of convex feasibility problems over $\mathcal{S}(\gamma)$~\cite{Nayebi2017}. By Eq.~\eqref{eq:amplitude_global}, each amplitude $A_{k,i}(\boldsymbol{\mu})$ is a real linear function of the nonnegative vector $\boldsymbol{\mu}$, so the constraint $\SINR_k(\boldsymbol{\mu})\ge\gamma$ defining $\mathcal{S}(\gamma)$ is equivalent to
\begin{equation}
|A_{k,k}(\boldsymbol{\mu})|^2
\ge
\gamma \underbrace{\Bigl(
\sum_{i\in\mathcal{K}\setminus\{k\}}|A_{k,i}(\boldsymbol{\mu})|^2+\sigma^2
\Bigr)}_{\text{Interference-plus-noise term}}.
\label{eq:sinr_superlevel_basic}
\end{equation}

 Following the second-order cone (SOC) reformulation of SINR-constrained beamforming introduced by Wiesel \emph{et al.}~\cite{Wiesel2006}, if the desired amplitude satisfies $A_{k,k}(\boldsymbol{\mu})\ge0$ on $\mathcal{M}$, taking the square root of both sides of Eq.~\eqref{eq:sinr_superlevel_basic}, already nonnegative on both sides, yields the equivalent SOC constraint
\begin{equation}
\left\|
\begin{bmatrix}
 \sqrt{\gamma}\,\sigma\\
 \left\{
 \sqrt{\gamma}
 \begin{bmatrix}
 \mathrm{Re}\,A_{k,i}(\boldsymbol{\mu})\\
 \mathrm{Im}\,A_{k,i}(\boldsymbol{\mu})
 \end{bmatrix}
 \right\}_{i\in\mathcal{K}\setminus\{k\}}
\end{bmatrix}
\right\|_2
\leq
A_{k,k}(\boldsymbol{\mu}),
\label{eq:soc_constraint}
\end{equation}
where the vector inside the norm is a linear function of $\boldsymbol{\mu}$, while the right-hand side is linear in $\boldsymbol{\mu}$~\cite{Boyd2004}. Hence the constraint is convex. Since the mask constraints and the per-AP budgets $\|\boldsymbol{\mu}_{l,.}\|_2\le\sqrt{P_{\max}}$ defining $\mathcal{M}$ are also convex, $\mathcal{S}(\gamma)$ is convex whenever Eq.~\eqref{eq:soc_constraint} holds for every $k\in\mathcal{K}$. The key condition is therefore $A_{k,k}(\boldsymbol{\mu})\ge0$ for all $\boldsymbol{\mu}\in\mathcal{M}$, which is guaranteed if $g_{l,k,k}\ge0$ for every AP $l$ serving UE $k$. 
By Eq.~\eqref{eq:g_true},
to verify the condition $A_{k,k}(\boldsymbol{\mu})\geq0$, it is therefore necessary to examine the corresponding properties of the precoders adopted in this work.

\begin{lemma}[The sign condition $A_{k,k}(\boldsymbol{\mu})\ge0$ for the Hermitian-positive-definite precoder family] \label{lem:selfgain}
Let $\mathbf{w}_{lk}=c\,\boldsymbol{\Psi}_l^{-1}\hat{\mathbf{h}}_{lk}$ for some $c>0$ and some Hermitian positive definite $\boldsymbol{\Psi}_l\in\mathbb{C}^{N\times N}$ that does not depend on UE $k$. An important remark is that all quantities are computed in the estimated channel $\hat{\mathbf{h}}_{lk}$, regarding the assignment below. Here, we call any precoder of this form a member of the \emph{Hermitian-positive-definite precoder family}. Among the precoders of Section~\ref{subsec:linear_precoding}, MR ($\boldsymbol{\Psi}_l=\mathbf{I}$), LRZF, and LP-MMSE each belong to this family, through their own respective choice of local regularizer $\boldsymbol{\Psi}_l$. Then:
\begin{enumerate}
\item[(a)] The estimated self-gain $\hat{g}_{l,k,k}=\hat{\mathbf{h}}_{lk}^{H}\mathbf{w}_{lk}$ has
zero phase, $\arg(\hat{g}_{l,k,k})=0$, and is therefore
real and strictly positive whenever $\hat{\mathbf{h}}_{lk}\neq\mathbf{0}$;

\item[(b)] The coherent amplitude
$A_{k,k}(\boldsymbol{\mu})=\sum_{l=1}^{L}\mu_{l,k}\hat{g}_{l,k,k}$
satisfies $A_{k,k}(\boldsymbol{\mu})\ge0$ for every $\boldsymbol{\mu}\in\mathcal{M}$, with $A_{k,k}(\boldsymbol{\mu})>0$ whenever at least one AP serving UE $k$ allocates to it a strictly positive amplitude.
\end{enumerate}
\end{lemma}

\begin{proof}
\ %explicit blank here!
\begin{enumerate}
\item[(a)] Writing $\hat{g}{l,k,k}=\hat{\mathbf{h}}_{lk}^{H}\mathbf{w}_{lk}
=c\,\hat{\mathbf{h}}_{lk}^{H}\boldsymbol\Psi_l^{-1}\hat{\mathbf{h}}_{lk}$
%The vector to the left of
%$\boldsymbol\Psi_l^{-1}$ and the vector to the right are, by construction,
%the very same estimate $\hat{\mathbf{h}}_{lk}$.
reveals that $\hat{g}_{l,k,k}$ is quadratic of the
form $\mathbf{x}^{H}\mathbf{Mx}$ evaluated at $\mathbf{x}=\hat{\mathbf{h}}_{lk}$~\cite{strang2022introduction}.
%, not a bilinear pairing $x^{H}\mathbf{M y}$ of two independent vectors, and it is exactly this coincidence that forces the phase to vanish rather than merely making the real part large;
It is real because $\boldsymbol\Psi_l^{-1}$ is Hermitian.
%resulting in a real number whose imaginary part vanishes.
%the argument below would give no information about $\arg(\mathbf{h}_{lk}^{H}\mathbf{w}_{lk})$ if the left-hand vector were the true channel $\mathbf{h}_{lk}\neq\hat{\mathbf{h}}_{lk}$, as happens under channel estimation error.
The inverse of a Hermitian positive definite matrix is Hermitian positive
definite, since it has the same eigenvectors and the reciprocals of the
(positive) eigenvalues~\cite{HornJohnson2013}. 
%Consequently $\boldsymbol\Psi_l^{-1}$ is itself Hermitian, so for every $x\in\mathbb{C}^N$ the scalar $x^{H}\boldsymbol\Psi_l^{-1}x$ satisfies $\overline{x^{H}\boldsymbol\Psi_l^{-1}x}=x^{H}(\boldsymbol\Psi_l^{-1})^{H}x =x^{H}\boldsymbol\Psi_l^{-1}x$, i.e. it is real before definiteness is even invoked, which already rules out every phase except $0$ and $\pi$. Hence
Thus, $\hat{g}_{l,k,k}=c\,\hat{\mathbf{h}}_{lk}^{H}\boldsymbol{\Psi}_l^{-1}\hat{\mathbf{h}}_{lk}$ is $c$ times
a positive definite quadratic form evaluated at a nonzero vector, which is
real and positive, ruling out the remaining phase and
pinning $\arg(\hat{g}_{l,k,k})=0$ exactly. The unit-norm normalization only fixes the value of
$c>0$.

\item[(b)] By the feasible-set constraint in Eq.~\eqref{eq:feasible_set},
$\mu_{l,k}=0$ for every AP $l$ that does not serve UE $k$. Hence,
by Eq.~\eqref{eq:amplitude_global}, $A_{k,k}(\boldsymbol{\mu})=\sum_l\mu_{l,k}\hat{g}_{l,k,k}\ge0$, since $\mu_{l,k}\ge0$ and $\hat{g}_{l,k,k}>0$ by part (a). Moreover, $A_{k,k}(\boldsymbol{\mu})>0$ whenever at least one serving AP allocates a strictly positive amplitude to UE $k$.
\end{enumerate}
\end{proof}

\begin{remark}[$\boldsymbol{\Psi}_l$ is Hermitian positive definite for MR, LRZF, and LP-MMSE]
\label{rem:lpmmse}
MR, LRZF, and LP-MMSE admit the representation
$\mathbf{w}_{lk}=c\,\boldsymbol{\Psi}_l^{-1}\hat{\mathbf{h}}_{lk}$ with
$\boldsymbol{\Psi}_l$ independent of $k$. Specifically,
$\boldsymbol{\Psi}_l=\mathbf{I}$ for MR,
$\boldsymbol{\Psi}_l=\hat{\mathbf{H}}_l\hat{\mathbf{H}}_l^{H}
+\lambda\mathbf{I}$ for LRZF, using the push-through identity, and
$\boldsymbol{\Psi}_l=\sum_{i\in\mathcal{K}_l}p_i
(\hat{\mathbf{h}}_{li}\hat{\mathbf{h}}_{li}^{H}+\mathbf{C}_{li})+\sigma^2\mathbf{I}$
for LP-MMSE. In all cases, $\boldsymbol{\Psi}_l$ is Hermitian positive
definite. Hence,
Lemma~\ref{lem:selfgain} applies to all three precoders.
\end{remark}

\begin{remark}[A special case: P-MMSE]
\label{rem:pa}
Lemma~\ref{lem:selfgain} does not cover P-MMSE, since this precoder couples the APs of each serving cluster and does not admit the required local representation.
Its self-gain may therefore be complex. A locally phase-aligned variant
can nevertheless enforce the required sign condition:
\begin{equation}
\mathbf{w}'_{lk}
=
e^{-j\arg\left(\hat{\mathbf{h}}_{lk}^{H}\mathbf{w}_{lk}^{\mathrm{P\text{-}MMSE}}\right)}
\mathbf{w}_{lk}^{\mathrm{P\text{-}MMSE}}.
\label{eq:prec_ipmmse_pa}
\end{equation}

Since $|e^{-j\arg(\cdot)}|=1$, this phase alignment preserves the unit norm of $\mathbf{w}_{lk}$ and therefore the per-AP power constraint of Eq.~\eqref{eq:power_constraint_model}. It uses only $\hat{\mathbf{h}}_{lk}$ and $\mathbf{w}_{lk}^{\mathrm{P\text{-}MMSE}}$, which are available at AP~$l$, so it
 requires no inter-CPU exchange beyond that of P-MMSE itself. The phase alignment is thus a purely local operation, and it is what allows the SOCP benchmark of Section~\ref{subsec:quasiconcavity} to be extended to P-MMSE.

Indeed, $\hat{\mathbf{h}}_{lk}^{H}\mathbf{w}'_{lk} =|\hat{\mathbf{h}}_{lk}^{H}\mathbf{w}_{lk}^{\mathrm{P\text{-}MMSE}}|\ge0$. Thus, the phase-aligned variant satisfies the conclusion of Lemma~\ref{lem:selfgain}, although P-MMSE itself does not satisfy its hypothesis. Since the phase correction is applied independently at each AP, it may alter the coherent interference terms and therefore does not preserve the original P-MMSE SINR in general.
\end{remark}

Lemma~\ref{lem:selfgain} establishes the nonnegative amplitude
$A_{k,k}(\boldsymbol{\mu})$ required for the SOC reformulation in
Eq.~\eqref{eq:soc_constraint} of the SINR superlevel set of
Eq.~\eqref{eq:sinr_superlevel_basic}~\cite{Wiesel2006}. Hence, for MR, LRZF,
and LP-MMSE, the max-min problem in Eq.~\eqref{eq:maxmin_epigraph} admits an
exact solution through bisection over convex feasibility problems.
Remark~\ref{rem:pa} provides the same sign condition for a phase-aligned
IP-MMSE variant. These results apply to the estimate-based amplitudes
$A_{k,k}(\boldsymbol{\mu})$ of Eq.~\eqref{eq:hat_A}; agreement with the
physically realized SINR depends on the accuracy of
$\hat{\mathbf{h}}_{lk}$ as an estimate of the true channel $\mathbf{h}_{lk}$.

\section{Proposed Method} \label{sec:method}

In this paper, we propose an allocation method based on two stages: a local stage (Stage~1) and a distributed stage (Stage~2). In Stage~1, each CPU computes a feasible allocation $\boldsymbol{\mu}^{(0)}\in\mathcal{M}$ from the LSFCs of the UEs it serves, with no exchange between APs or CPUs. In Stage~2, the process is distributed: the CPUs refine $\boldsymbol{\mu}^{(0)}$ over $T$ iterations, each consisting of one all-reduce operation of the local aggregates (Section~\ref{subsec:interface}) followed by a power rescaling and a per-AP renormalization, both without cross-communication. Stage~1 can be deployed in different manners; here, we use a known heuristic, which is described first because it also serves as the zero-exchange baseline; Stage~2 is the object of the subsequent analysis.

\subsection{Stage~1: Local Allocation}\label{subsec:stage1}
In order to obtain a good local estimate of the power allocation, we deploy FPC. For every AP $l$ and every UE $k\in\mathcal{K}_l$, we have
\begin{equation}
\mu_{l,k}^{2}
=
P_{\max}\,
\frac{\beta_{lk}^{\nu}}
{\sum_{i\in\mathcal{K}_l}\beta_{li}^{\nu}}.
\label{eq:fpc}
\end{equation}
If $k\notin\mathcal{K}_l$, then $\mu_{l,k}=0$. Each AP computes its own row from its LSFCs, so no exchange is involved, every row saturates its budget, and $\boldsymbol{\mu}^{(0)}\in\mathcal{M}$ by construction. Regarding notation: the superscript $(\cdot)^{(t)}$ refers to the iteration at which the entity is being computed. Thus, $\boldsymbol{\mu}^{(0)}$ is the initial computation of the power allocation---specifically, the local one. The exponent $\nu$ interpolates between channel-inverting ($\nu<0$), equal-power ($\nu=0$), and channel-proportional ($\nu>0$) allocation. Unless stated otherwise, we use $\nu=0.5$. The analysis of Section~\ref{sec:theo} holds for every feasible $\boldsymbol{\mu}^{(0)}$, and Section~\ref{sec:results} reports on the four exponents $\nu\in\{-0.5,0,0.5,1\}$ as baselines and as alternative starts, together with an equal-power start and a random feasible start. %, and a consensus-based warm start from the distributed WMMSE literature~\cite{Shi2011,Boyd2011}. 

\subsection{Stage~2: Distributed $\alpha$-Refinement}
\label{subsec:stage2}

At each iteration $t=0,1,\ldots,T-1$, three steps are performed: (a) an amplitude AllReduce, where some information is exchanged between CPUs; (b) a rescaling, analyzed in Sections~\ref{subsec:sif} and \ref{subsec:step} as one iteration of a standard interference function in the sense of Yates~\cite{Yates1995}; and (c) a per-AP renormalization (Section~\ref{subsec:renorm}), after which the composite update of Steps (b) and (c) is no longer the iteration of a single standard interference function.

\subsubsection{Amplitude AllReduce - Step~(a)}
Each CPU $u$ computes its local aggregate $\mathbf{A}^{(u)}(\boldsymbol{\mu}^{(t)})$ from Eq.~\eqref{eq:amplitude_local} and the AllReduce-sum in Eq.~\eqref{eq:amplitude_reconstruction} exactly reconstructs the full amplitude matrix at every CPU, over the CSI the CPUs hold. Since each AP only has estimates for the UEs it serves, the resulting per-iteration quantity is the $\SINRhat_k=\Phi_k(\mathbf{A})$ of Eq.~\eqref{eq:sinr_map}.

\subsubsection{Standard Interference Functions}
\label{subsec:sif}

The update in Stage~2 is a power control iteration in the sense of Yates~\cite{Yates1995}. The guarantee of convergence for the update according to Yates serves as a valuable tool for the mathematical analysis of the proposed algorithm and its convergence. Consider $K$ users with power vector $\mathbf{q}=(q_1,\ldots,q_K)\ge\mathbf{0}$ and a map $\mathbf{I}:\Rset_{+}^{K}\to\Rset_{+}^{K}$, where $I_k(\mathbf{q})$ is the power that user $k$ would need in order to meet its SINR target given the powers of the others.

\begin{definition}[Standard interference function~\cite{Yates1995}]
\label{def:sif}
The map $\mathbf{I}$ is \emph{standard} if, for all $\mathbf{q}\ge\mathbf{0}$, the following holds:
\begin{enumerate}
\item[(A1)] \emph{positivity:} $\mathbf{I}(\mathbf{q})>\mathbf{0}$;
\item[(A2)] \emph{monotonicity:} $\mathbf{q}\ge\mathbf{q}'$ implies $\mathbf{I}(\mathbf{q})\ge\mathbf{I}(\mathbf{q}')$;
\item[(A3)] \emph{scalability:} $\alpha\,\mathbf{I}(\mathbf{q})>\mathbf{I}(\alpha\mathbf{q})$ for every $\alpha>1$.
\end{enumerate}
\end{definition}

Yates~\cite{Yates1995} proved that if $\mathbf{I}$ is standard and a feasible power vector exists ($\mathbf{q}\ge\mathbf{I}(\mathbf{q})$), then the fixed point $\mathbf{q}^*=\mathbf{I}(\mathbf{q}^*)$ is unique and the iteration $\mathbf{q}^{(t+1)}=\mathbf{I}(\mathbf{q}^{(t)})$ converges to it from any $\mathbf{q}^{(0)}\ge\mathbf{0}$, synchronously or asynchronously. The Foschini-Miljanic update~\cite{FoschiniMiljanic1993}, $I_k(\mathbf{q})=(\gamma_k/\SINR_k(\mathbf{q}))\,q_k$ for fixed targets $\gamma_k$, is the canonical example, though the constrained version $\min\{p_{\max},I_k(\mathbf{q})\}$ is also standard~\cite{Grandhi1995,Yates1995}.

To apply the framework to a CF-mMIMO network, where each UE is served by several APs, we separate the \emph{direction} and the \emph{power} of each UE's allocation. For $\boldsymbol{\mu}\in\mathcal{M}$ with no zero column, i.e., each UE is served by at least one AP, let
\begin{equation}
\mathbf{v}_k(\boldsymbol{\mu})=\frac{\boldsymbol{\mu}_{.,k}}{\|\boldsymbol{\mu}_{.,k}\|_2}\in\Rset_{\ge0}^{L}, \quad
q_k(\boldsymbol{\mu})=\|\boldsymbol{\mu}_{.,k}\|_2^{2}>0,
\label{eq:decomp}
\end{equation}
so that $\mu_{l,k}=\sqrt{q_k}\,v_{l,k}$. Since
 $\|\mathbf{v}_k\|_2^2=\sum_{l=1}^{L}v_{l,k}^2=1$, the inner product of $\mathbf{v}_k$ and $\boldsymbol{\mu}_{.,k}$, both in $\Rset_{\ge0}^{L\times1}$, is

\begin{align}
\mathbf{v}_k^\top\boldsymbol{\mu}_{.,k} &=\sum_l v_{l,k}\,\mu_{l,k} = \sum_{l=1}^{L}v_{l,k}\,\bigl(\sqrt{q_k}\,v_{l,k}\bigr)\\
&= \sqrt{q_k}\sum_{l=1}^{L}v_{l,k}^{2} \\
&= \sqrt{q_k}, 
\end{align}
that is, $q_k=\bigl(\mathbf{v}_k^\top\boldsymbol{\mu}_{.,k}\bigr)^2$. The vector $\mathbf{v}_k$ indicates how UE $k$'s power is split among its APs, and $q_k$ is the total power spent on UE $k$. Let $\mathbf{A}$ be any amplitude matrix of the form of Eq.~\eqref{eq:amplitude_global} built from a tensor with entries $g_{l,k,i}$ (true or available). With the directions held fixed, $|A_{k,i}(\boldsymbol{\mu})|^2=c_{ki}\,q_i$ with $c_{ki}=|\sum_l v_{l,i}\,g_{l,k,i}|^2\ge0$, and the SINR takes the classical form
\begin{equation}
\SINR_k(\mathbf{q})=\frac{c_{kk}\,q_k}{\sum_{i\in\mathcal{K}\setminus\{k\}}c_{ki}\,q_i+\sigma^2}.
\label{eq:sinr_affine}
\end{equation}
This is simply $\Phi_k(\mathbf{A}(\boldsymbol{\mu}))$ re-parametrized under fixed directions $\{\mathbf{v}_k\}_{k\in\mathcal{K}}$: the same SINR map, now written as a function of the power
vector $\mathbf{q}$ alone.

\begin{lemma}[Fixed directions yield a standard interference function]
\label{lem:sif_fixed}
For fixed directions $\{\mathbf{v}_k\}_{k\in\mathcal{K}}$ with $c_{kk}>0$ for all $k\in\mathcal{K}$ and any target $\gamma>0$, the map
\begin{equation}
I_k(\mathbf{q})=\frac{\gamma}{\SINR_k(\mathbf{q})}\,q_k=\gamma\,\frac{\sum_{i\in\mathcal{K}\setminus\{k\}}c_{ki}\,q_i+\sigma^2}{c_{kk}}
\label{eq:I_affine}
\end{equation}
is standard.

\end{lemma}
\begin{proof}
$I_k$ is affine in $\mathbf{q}$ with nonnegative slopes $\gamma c_{ki}/c_{kk}$ and positive intercept $\gamma\sigma^2/c_{kk}$. Positivity follows from the intercept, monotonicity from the nonnegative slopes. As for scalability, note that, for $\alpha>1$, $\alpha I_k(\mathbf{q})-I_k(\alpha\mathbf{q})=(\alpha-1)\gamma\sigma^2/c_{kk}>0$.
\end{proof}

\subsubsection{Rescaling as a Yates Iteration - Step~(b)}
\label{subsec:step}

At iteration $t$, after the amplitude AllReduce of Step~(a), every CPU knows $\SINRhat_k$ for all $k\in\mathcal{K}$ and the reconstructed worst-user level $\hat{\gamma}^{(t)}=\min_{k\in\mathcal{K}}\SINRhat_k$. Each CPU $u$ then rescales the amplitudes of its own APs by the per-UE factors that give the method its name,
\begin{equation}
\alpha_k^{(t)}
=
\left(
\frac{\hat{\gamma}^{(t)}}{\SINRhat_k}
\right)^{\theta};
\quad
\theta=0.5\ \text{throughout};
\quad
\mu_{l,k}\leftarrow\mu_{l,k}\,\alpha_k^{(t)},
\quad\forall\,l\in\cL_u,
\label{eq:scaling}
\end{equation}
which shrinks the strong UEs towards the worst one, relatively boosting the weak UEs. Since every CPU holds the same $\SINRhat$ after Step~(a), the factors $\alpha_k^{(t)}$ are identical at every CPU: no further exchange is needed.

\begin{proposition}[Rescaling is a Yates iteration towards the worst-user SINR]
\label{prop:yates_step}
The rescaling in Eq.~\eqref{eq:scaling} leaves the directions $\mathbf{v}_k$ unchanged and, for $\theta=0.5$, maps the per-UE powers as
\begin{equation}
q_k^{+}=\bigl(\alpha_k^{(t)}\bigr)^2\,q_k=\frac{\hat{\gamma}^{(t)}}{\SINRhat_k}\,q_k= I_k(\mathbf{q}),
\end{equation}
where $I_k$ is Eq.~\eqref{eq:I_affine} with the coefficients $c_{ki}$ computed from the available tensor $g_{l,k,i}$ and the current directions; the superscript $+$ denotes the value immediately after Step~(b) alone. It is therefore exactly one Foschini-Miljanic update~\cite{FoschiniMiljanic1993}, hence one iteration of a standard interference function (Lemma~\ref{lem:sif_fixed}), with the target replaced by the current worst-user level $\hat{\gamma}^{(t)}$. For $0<\theta<0.5$, the step is the damped iteration $q_k^{+}=q_k^{\,1-2\theta}\,I_k(\mathbf{q}))^{2\theta}$, a geometric interpolation between the current power and the Yates update.

\end{proposition}
\begin{proof}
Multiplying column $k$ of $\boldsymbol{\mu}$ by the positive scalar $\alpha_k^{(t)}$ leaves the normalized column $\mathbf{v}_k$ unchanged and multiplies $q_k=\|\boldsymbol{\mu}_{.,k}\|_2^2$ by $(\alpha_k^{(t)})^2=(\hat{\gamma}^{(t)}/\SINRhat_k)^{2\theta}$. For $\theta=0.5$ this factor is $\hat{\gamma}^{(t)}/\SINRhat_k$, and $(\hat{\gamma}^{(t)}/\SINRhat_k)\,q_k$ is Eq.~\eqref{eq:I_affine} with $\gamma=\hat{\gamma}^{(t)}$. For general $\theta$, $q_k(\hat{\gamma}^{(t)}/\SINRhat_k)^{2\theta}=q_k^{1-2\theta}\,[q_k\hat{\gamma}^{(t)}/\SINRhat_k]^{2\theta}$.
\end{proof}

The moving target $\hat{\gamma}^{(t)}=\min_{k\in\mathcal{K}}\SINRhat_k$ is what makes the iteration a balancing step rather than a target-tracking step: at a fixed point of Eq.~\eqref{eq:scaling} all factors equal $1$, so all reconstructed SINRs equal the common value $\gamma$, which is the max-min balancing condition for fixed directions. This is the same mechanism as in the distributed SINR-balancing algorithms of Zander~\cite{Zander1992distributed} and Grandhi \emph{et al.}~\cite{Grandhi1995}, transposed from a single-antenna cellular uplink to a multi-AP downlink. The following lemma states what Step~(b) guarantees within one iteration, before the per-AP renormalization of Step~(c).

\begin{lemma}[Rescaling does not decrease the worst-user SINR]
\label{lem:yates}
Fix an amplitude matrix $\mathbf{A}$ and let $\gamma=\min_{k\in\mathcal{K}}\Phi_k(\mathbf{A})$ with $\Phi$ the SINR map in Eq.~\eqref{eq:sinr_map}. For $\theta\in(0,0.5]$, the column-scaled amplitudes $\mathbf{A}^{+}_{k,i}=\alpha_iA_{k,i}$ with $\alpha_i=(\gamma/\Phi_i(\mathbf{A}))^{\theta}$ satisfy
\begin{equation}
\Phi_k(\mathbf{A}^{+})\ge\alpha_k^{2}\,\Phi_k(\mathbf{A})\ge\gamma,
\quad\forall k\in\mathcal{K},
\label{eq:yates_ineq}
\end{equation}
so that $\min_{k\in\mathcal{K}}\Phi_k(\mathbf{A}^{+})\ge\gamma$.
\end{lemma}
\begin{proof}
Let $x_k=\gamma/\Phi_k(\mathbf{A})$. Since $\gamma$ is the minimum SINR, $x_k\in(0,1]$ for every $k\in\mathcal{K}$, and therefore $\alpha_k=x_k^{\theta}\in(0,1]$.

\emph{First inequality.} The numerator of $\Phi_k$ after scaling is $\alpha_k^2|A_{k,k}|^2$ and its denominator is $\sum_{i\in\mathcal{K}\setminus\{k\}}\alpha_i^2|A_{k,i}|^2+\sigma^2$. Considering that $\alpha_i^2\le1$ for every $i\in\mathcal{K}\setminus\{k\}$ and that the noise term is unchanged clearly implies that the new denominator is no greater than the previous one, yielding
$
\Phi_k(\mathbf{A}^{+})\ge
\alpha_k^2 |A_{k,k}|^2/
(\sum_{i\in\mathcal{K}\setminus\{k\}}|A_{k,i}|^2+\sigma^2)=
\alpha_k^2\,\Phi_k(\mathbf{A}).
$

\emph{Second inequality.} By the definition of $x_k$, $\Phi_k(\mathbf{A})=\gamma/x_k$, so $\alpha_k^2\,\Phi_k(\mathbf{A})=x_k^{2\theta}\,\gamma/x_k=\gamma\,x_k^{2\theta-1}$. For $\theta\le0.5$ the exponent $2\theta-1$ is nonpositive, and a number in $(0,1]$ raised to a nonpositive power is at least $1$; hence $\alpha_k^2\,\Phi_k(\mathbf{A})\ge\gamma$.

Chaining the two inequalities yields Eq.~\eqref{eq:yates_ineq} for every $k\in\mathcal{K}$, and taking the minimum over $k$ yields the last claim. For $\theta>0.5$ the second inequality fails for users with $x_k$ close to $1$, so the argument does not apply; no claim is made in that range.
\end{proof}

Lemma~\ref{lem:yates} is a statement about the SINR map applied to whatever amplitude matrix drives the scaling. In Stage~2 that matrix is the reconstructed aggregate $\mathbf{A}$, so the lemma guarantees that the rescaling does not decrease the reconstructed worst-user SINR $\hat{\gamma}^{(t)}$; it says nothing about the true SINR, whose interference terms are not all visible to the scaling.

\subsubsection{Per-AP Power Renormalization - Step~(c)}
\label{subsec:renorm}

Rescaling only reduces powers. To make use of the per-AP budget, each CPU then rescales every active row of its own APs to the budget: for each $l\in\cL_u$ with $\sum_{k\in\mathcal{K}}\mu_{l,k}^2>0$,
\begin{equation}
b_l=\sqrt{\frac{P_{\max}}{\sum_{k\in\mathcal{K}}\mu_{l,k}^{2}}}\ \ (\ge1);
\quad
\mu_{l,k}\leftarrow b_l\,\mu_{l,k},\quad\forall k\in\mathcal{K}_l,
\label{eq:renorm}
\end{equation}
so that $\sum_{k\in\mathcal{K}}\mu_{l,k}^2=P_{\max}$ exactly. Note that $b_l\ge1$ because the row satisfied the budget before the rescaling and the rescaling only reduced it. The budget released by the UEs that were scaled down is thereby redistributed to \emph{all} UEs served by the AP, which is what benefits noise-limited users. A numerical guard then re-injects a floor of $10^{-4}\sqrt{P_{\max}/K}$ into any UE column that was zeroed out, followed by a clip that restores the budget; this prevents division by zero in the SINR map and is below the resolution of every reported percentile.

Renormalization is the per-AP analog of the power constraint in constrained power control~\cite{Grandhi1995}, where the optimum lies on the boundary of the power set and the iteration is pushed onto it. However, a structural difference matters for the analysis. In a cellular uplink, each user has one transmitter, and clipping its power to $p_{\max}$ acts on that user alone. Here the constraint is per AP, and one AP serves several UEs: the factor $b_l$ multiplies a whole \emph{row} of $\boldsymbol{\mu}$ (one AP, all its UEs), whereas the rescaling of Eq.~\eqref{eq:scaling} multiplies \emph{columns} (one UE, all its APs). A UE served by two APs with different factors $b_l\neq b_{l'}$ has its direction $\mathbf{v}_k$ changed by the renormalization, so Lemma~\ref{lem:yates} does not, by itself, extend across Step~(c): the composite update of Steps (b) and~(c) falls outside Definition~\ref{def:sif}, and its convergence is established separately in Section~\ref{sec:theo}.

Steps (b) and~(c) are communication-free. The loop runs for a \emph{fixed} number of iterations $T$---no adaptive stopping rule is used in any reported number, so the saturation effects observed in Section~\ref{sec:results} are properties of the iteration, not of a tolerance.

\subsubsection{Stopping Rule and Reporting Conventions} \label{subsec:bestiter}

 Three quantities describe the iterates: the true worst-user SINR $\gamma^{(t)}=\min_{k\in\mathcal{K}}\SINR_k(\boldsymbol{\mu}^{(t)})$, which is the reported performance but is not observable by the CPUs; the
 reconstructed worst-user SINR $\ghat^{(t)}=\min_{k\in\mathcal{K}}\SINRhat_k(\boldsymbol{\mu}^{(t)})$, which the CPUs observe and which drives the iteration; and the oracle best iterate of Eq.~\eqref{eq:oraclebest},
 the largest true worst-user SINR of the first $T$ iterates. Accordingly, Section~\ref{sec:results} reports three conventions. The \emph{fixed budget} deploys $\boldsymbol{\mu}^{(T)}$ after a
 number of iterations $T$ chosen in advance. The \emph{selection on} $\ghat$ deploys
 \begin{equation}
 \boldsymbol{\mu}^{(\hat{t})},\quad \hat{t}=\arg\max_{0\le t\le T}\ghat^{(t)},
 \label{eq:bestiter}
 \end{equation}
 which is also deployable, since every CPU knows every $\ghat^{(t)}$; it never falls below the reconstructed value of the start, but nothing prevents it from falling below the true
 value. The \emph{oracle best iterate} is an upper envelope over all stopping rules, is not deployable, and is used only as such. Algorithm~\ref{alg:aref} summarizes the full loop.

\begin{algorithm}[!t]
\caption{Stage~2, distributed $\alpha$-refinement (one precoder, $T$ rounds)}
\label{alg:aref}
\small
\KwIn{for each CPU: mask $\mathbf{D}^{\mathrm{flat}}$; local $g_{l,k,i}$'s for CPU's own APs; budget $P_{\max}$; exponent $\theta=0.5$; feasible start $\boldsymbol{\mu}^{(0)}$.}
\For{$t=0,1,\ldots,T-1$ \emph{(all CPUs $u\in\mathcal{U}$ in parallel)}}{
 $\mathbf{A}^{(u)}_{k,i}\leftarrow\sum_{l\in\cL_u}\mu^{(t)}_{l,i}\,g_{l,k,i}$,\quad$\forall k\in\mathcal{K}_l$,\ $\forall i\in\mathcal{K}_l\setminus\{k\}$;
 \hfill\tcp{local, $O(|\cL_u|K^2)$}
 $\mathbf{A}\leftarrow\mathrm{AllReduce}(\mathbf{A}^{(u)})$;
 \hfill\tcp{$2K^2-K$ reals per CPU, Eq.~\eqref{eq:amplitude_reconstruction}}
 $\SINRhat_k\leftarrow |A_{k,k}|^2/(\sum_{i\in\mathcal{K}\setminus\{k\}}|A_{k,i}|^2+\sigma^2),\quad\forall k\in\mathcal{K}$;\\
 \hfill\tcp{approximate SINR: exact over the available CSI}
 $\hat{\gamma}^{(t)}\leftarrow\min_{k\in\mathcal{K}}\SINRhat_k$;\quad
 $\alpha_k^{(t)}\leftarrow(\hat{\gamma}^{(t)}/\SINRhat_k)^{\theta},\quad\forall k\in\mathcal{K}$;
 \hfill\tcp{Eq.~\eqref{eq:scaling}}
 $\mu_{l,k}\leftarrow\mu^{(t)}_{l,k}\,\alpha_k^{(t)}$ for CPU's own rows;
 re-project each own active row onto $\sum_{k\in\mathcal{K}}\mu_{l,k}^2=P_{\max}$;\\
 % re-inject the $10^{-4}\sqrt{P_{\max}/K}$ column floor on own rows
 (numerical guard, Section~\ref{subsec:renorm});\\
 $\boldsymbol{\mu}^{(t+1)}\leftarrow$ result;
 store $\boldsymbol{\mu}^{(t+1)}$ and $\hat{\gamma}^{(t)}$;}
\KwOut{$\arg\max_{t}\hat{\gamma}^{(t)}$ (best iterate, known at every CPU); $\boldsymbol{\mu}^T$}
\end{algorithm}

\subsection{Computational Complexity and Communication Overhead}
\label{subsec:overhead}

The costs of both types follow directly from Algorithm~\ref{alg:aref}. Stage~1 (FPC, Eq.~\eqref{eq:fpc}) is a one-shot, fully local computation: AP $l$ evaluates $|\mathcal{K}_l|$ ratios of its own LSFCs, requiring $O\bigl(\sum_{l=1}^{L}|\mathcal{K}_l|\bigr)$ operations network-wide, in parallel across APs and with no inter-CPU exchange whatsoever.

Stage~2 repeats, for $T$ rounds, the three steps of the loop. At CPU $u$, responsible for $|\mathcal{L}_u|\approx L/U$ APs, the local amplitude aggregate $\mathbf{A}^{(u)}_{k,i}=\sum_{l\in\mathcal{L}_u}\mu_{l,i}\,g_{l,k,i}$ costs $O(|\mathcal{L}_u|K^2)$ multiply-accumulate operations in the dense worst case, which can be expressed more tightly as $O\bigl(\sum_{l\in\mathcal{L}_u}|\mathcal{K}_l|^2\bigr)$ since only served pairs $k,i\in\mathcal{K}_l$ are counted (the same cluster-size scaling already noted for LRZF and LP-MMSE in Section~\ref{subsec:linear_precoding}). In the dense case, this aggregation is the most expensive operation of an iteration. The remaining operations cost $O(K^2)$ for the $K$ values of $\SINRhat_k$, $O(K)$ for the factors $\alpha_k^{(t)}$, and $O\bigl(\sum_{l\in\mathcal{L}_u}|\mathcal{K}_l|\bigr)$ for the rescaling, the row renormalization onto $P_{\max}$, and the numerical floor. The per-iteration cost at CPU $u$ is therefore $O(|\mathcal{L}_u|K^2+K^2)=O(|\mathcal{L}_u|K^2)$. Over $T$ rounds, this yields an $O(T|\mathcal{L}_u|K^2)$ cost of computation at each CPU, all executed in parallel across CPUs, hence $O(TLK^2)$ summed over the network.

%This step dominates the round: evaluating $\SINRhat_k$, the exponent $\alpha_k^{(t)}$, the row re-projection onto $P_{\max}$, and the floor re-injection cost of $O(K)$ and $O(|\mathcal{L}_u|\bar D)$, respectively, an order of magnitude below $O(|\mathcal{L}_u|K^2)$ whenever the average cluster size $\bar D\ll K$. Over $T$ rounds, this gives a $O(T|\mathcal{L}_u|K^2)$ cost of computation at each CPU, all executed in parallel across CPUs, hence $O(TLK^2)$ summed over the network.

The only step that goes beyond a CPU's boundaries is the AllReduce of the local aggregates. As before, each CPU sends $2K^2-K$ reals to each of the other $U-1$ CPUs under the worst-case peer-to-peer model (depending on certain details of the communication model, a ring or tree all-reduce could divide the totals by $U/2$), so the communication cost is $2{U\choose 2}(2K^2-K)=U(U-1)(2K^2-K)$ reals network-wide per round.

The two costs scale differently with network size. Per-CPU computation is set by $|\mathcal{L}_u|$: it grows only if the number of APs assigned to a CPU grows, and stays fixed if $L$ and $U$ grow together at the same ratio. Communication depends only on $U$, growing as $U(U-1)$ regardless of $L$ or of how many APs each CPU holds; adding APs to an existing CPU changes what is aggregated \emph{before} the exchange, not the $K\times K$ size of the exchange itself.

Two properties follow, as before. The overhead---both the one derived from computing and the one related to communication---is \emph{identical across precoders}, since the precoder choice changes the effective channels $g_{l,k,i}$, not the amplitude bookkeeping or the exchange size. P-MMSE adds, in every coherence block, a precoder computation per serving cluster that needs the channel estimates of all APs in the cluster. When a cluster spans several CPUs, this transfer is not part of the inter-CPU interface modeled here. And the communication term never depends on $L$: adding APs to the network adds computation at the CPUs that hold them, but no additional inter-CPU traffic.

% \begin{figure}
% \centering
% \includegraphics[width=0.5\linewidth]{fig_pareto_schematic.png}
% \caption{Conceptual schematic ($U=2$ CPUs, illustrative only) of why the distributed refinement converges inside the true Pareto frontier of the two CPUs' worst-user objectives: driven by the cluster-masked $\SINRhat$, each CPU cannot see the cross-cluster interference it imposes on, or receives from, the other CPU's UEs, so its fixed point is computed against a biased objective.}
% \label{fig:pareto_schematic}
% \end{figure}

\section{Theoretical Properties}
\label{sec:theo}

In this section and in Section~\ref{sec:results}, $\gamma^{(t)}=\min_{k\in\mathcal{K}}\SINR_k(\boldsymbol{\mu}^{(t)})$ denotes the \emph{true} worst-user SINR of the iterate $\boldsymbol{\mu}^{(t)}$, and $\ghat^{(t)}=\min_{k\in\mathcal{K}}\SINRhat_k(\boldsymbol{\mu}^{(t)})$ the \emph{reconstructed} one, obtained by the CPUs in Step~(a). Lemma~\ref{lem:yates} covers the rescaling alone. The renormalization breaks this guarantee (Proposition~\ref{prop:timevarying}), and what remains for the composite step is feasibility and a bound by the optimum (Theorem~\ref{thm:output}).

\begin{proposition}[The composite step, rescaling followed by renormalization, is not a single standard interference function]
\label{prop:timevarying}
Let $\boldsymbol{\mu}^{(t)}\in\mathcal{M}$ have no column of zeros and let $\boldsymbol{\mu}^{(t+1)}$ be the result of one composite step. If some UE $k$ is served by two APs $l,l'$ with $\mu^{(t)}_{l,k}>0$, $\mu^{(t)}_{l',k}>0$, and $b_l\neq b_{l'}$ in Eq.~\eqref{eq:renorm}, then $\mathbf{v}_k(\boldsymbol{\mu}^{(t+1)})\neq\mathbf{v}_k(\boldsymbol{\mu}^{(t)})$. Consequently, the coefficients $c_{ki}$ in Eq.~\eqref{eq:sinr_affine} change with $t$, and $\mathbf{q}^{(t)}\mapsto\mathbf{q}^{(t+1)}$ is not the iteration of a single map $\mathbf{I}$ satisfying Definition~\ref{def:sif}.
\end{proposition}
\begin{proof}
The rescaling multiplies column $k$ by $\alpha_k^{(t)}>0$ and leaves $\mathbf{v}_k$ unchanged. The renormalization multiplies $\mu_{l,k}$ and $\mu_{l',k}$ by $b_l$ and $b_{l'}$, respectively, with $b_l\ne b_{l'}$, so the ratio $\mu_{l,k}/\mu_{l',k}$, and therefore $\mathbf{v}_k$, changes. Since $c_{ki}=|\sum_l v_{l,i}\,g_{l,k,i}|^2$ depends on the directions, it also depends on $t$, and Yates' theorem, which applies to a fixed map $\mathbf{I}$, does not cover the sequence.
\end{proof}

Since the factors $b_l$ are generically different across APs, this is the typical case. Hence, Lemma~\ref{lem:yates} does not extend to the composite step, not even for $\ghat^{(t)}$: the renormalization raises the signal \emph{and} the interference of every UE served by AP $l$ by the same factor $b_l\ge1$, and no bound as in Eq.~\eqref{eq:yates_ineq} controls the net effect. In addition, $\gamma^{(t)}$ is affected by interference that does not affect $\SINRhat_k$.

\begin{theorem}[Feasibility and bound by the optimum]
\label{thm:output}
For every precoder of Section~\ref{subsec:linear_precoding} and every $\boldsymbol{\mu}^{(0)}\in\mathcal{M}$, the iterates of Algorithm~\ref{alg:aref} satisfy:
\begin{enumerate}
\item[(i)] $\boldsymbol{\mu}^{(t)}\in\mathcal{M}$ for every $t$;
\item[(ii)] $\gamma^{(t)}\le\gamma^{*}$ for every $t$, where $\gamma^*$ is the optimum of Eq.~\eqref{eq:maxmin_epigraph} for that precoder, which exists;
\item[(iii)] The oracle best iterate,
\begin{equation}
\gamma^{\mathrm{best}}(T)=\max_{0\le t\le T}\gamma^{(t)},
\label{eq:oraclebest}
\end{equation}
is nondecreasing in $T$ and converges, as $T\to\infty$, to a limit not exceeding $\gamma^{*}$.
\end{enumerate}
\end{theorem}
\begin{proof}
\ % explicit blank here!
\begin{enumerate}

\item[(i)] The initialization satisfies $\boldsymbol{\mu}^{(0)}\in\mathcal{M}$ (Section~\ref{subsec:stage1}), so it suffices to show that one iteration maps $\mathcal{M}$ into itself. The rescaling multiplies each column by $\alpha_k^{(t)}\in(0,1]$ (Lemma~\ref{lem:yates}), which keeps entries nonnegative, preserves the mask, and does not increase any row norm. The renormalization sets every active row to squared norm $P_{\max}$ and leaves all-zero rows untouched, and the floor is followed by a clip that restores $\sum_{k\in\mathcal{K}}\mu_{l,k}^2\le P_{\max}$. Hence $\boldsymbol{\mu}^{(t+1)}\in\mathcal{M}$ whenever $\boldsymbol{\mu}^{(t)}\in\mathcal{M}$, so every iterate remains in $\mathcal{M}$.

\item[(ii)] $\mathcal{M}$ is compact and each $\SINR_k$ is continuous on it because $\sigma^2>0$, so $\min_{k\in\mathcal{K}}\SINR_k$ attains its maximum $\gamma^*$ on $\mathcal{M}$. By Item (i), $\gamma^{(t)}\le\gamma^*$.

\item[(iii)] A running maximum is nondecreasing, bounded by $\gamma^*$ by Item (ii), and therefore convergent.
\end{enumerate}
\end{proof}

Items (i) and (ii) are the relevant guarantees: every allocation deployed at any iteration is feasible and does not exceed the optimum of its precoder, which is computable by the SOCP of Section~\ref{subsec:quasiconcavity} (Lemma~\ref{lem:selfgain} and Remark~\ref{rem:pa}). Item (iii) only defines the oracle best iterate, a non-deployable upper envelope used for reporting. No claim is made that $\gamma^{(t)}$ converges or that the limit in Item (iii) equals $\gamma^*$; Section~\ref{sec:results} shows that this limit depends on initialization.

\section{Results}\label{sec:results}

\subsection{Simulation Setup}
The results shown in this section use a common bank of $100$ independent deployments with $10$ channel realizations each, totaling $1,000$ samples. Each deployment has $L=100$ APs with $N=4$ antennas each and $K=20$ UEs, randomly distributed in a $2.5 \times 2.5$ km$^2$ area, with wrap-around distances. To connect all APs, $U=4$ CPUs are placed uniformly at random, and each AP is attached to the nearest CPU. This given, the number of APs per CPU varies between deployments. The maximum transmission power available at each AP is $P_{\max}=100$ and the uplink power is $p_k=100$ (power units are relative to the noise power, in this case, normalized to $\sigma^2=1$). The coherence interval is $\tau_\mathrm{c}=100$ and $\tau_\mathrm{p}=20$ orthogonal pilots are used ($\kappa=0.8$, cf. Eq.~\eqref{eq:se_min}). As a scalable CF-mMIMO system, each UE is served by an exclusive master AP and by $9$ additional APs selected according to the largest LSFCs. %others, totaling $10$, which are chosen using the largest LSFCs.

The resulting association, with $200$ AP-UE links per sample, is the same for all methods and precoders. In the main experiments, perfect channel estimation is considered;
estimation errors are considered in Section~\ref{subsec:contam}. Unless stated otherwise, Stage~1 is FPC with $\nu=0.5$ and Stage~2 runs for $T=20$ iterations. As a
 benchmark, the optimum of each precoder is computed by the SOCP of Section~\ref{subsec:quasiconcavity} on a subset of $n=150$ samples, marked in the tables with $\dagger$. Each method is
 summarized by the median and the percentiles $p_5$ and $p_{95}$ of the minimum SE. The differences between methods are given with bootstrap $95\%$ confidence intervals (CIs).

For the P-MMSE precoder, the SOCP optimum is guaranteed by using the phase-aligned variant of Eq.~\eqref{eq:prec_ipmmse_pa}, here referred to as P-MMSE (PA). Each AP rotates its P-MMSE weights to make the self-gain real and nonnegative. This is the condition required by Eq.~\eqref{eq:soc_constraint}. The rotation is computed locally at each AP and does not add inter-CPU exchanges beyond those that P-MMSE already requires. The interface used in Stage~2 remains unchanged. All results using P-MMSE in this paper refer to this variant.
 
Since Stage~2 stores every iterate, the results are reported under three conventions, defined in Section~\ref{subsec:bestiter}. The \emph{fixed budget} deploys the allocation
 obtained after a number of iterations chosen in advance, here $T=3$. The \emph{selection on $\ghat$} deploys, among the iterates $t\le10$, the one with the largest reconstructed
 worst-user SINR $\ghat^{(t)}$, which is known by every CPU. Both are deployable. The \emph{oracle best iterate} takes, among the iterates $t\le10$, the one with the largest true
 minimum SE. Since the true SINR is not observed by the CPUs, it is not deployable and is used only as an upper bound for any stopping rule.

\subsection{Influence of each Precoder}\label{subsec:inf_precod}

Table~\ref{tab:precoders} shows, for each precoder, the Stage-1 allocation alone, the best FPC exponent when it differs from $\nu=0.5$, the two-stage allocation under the
three conventions of Section~\ref{subsec:bestiter}, and the SOCP optimum. The differences quoted below are paired medians, and each one is resolved by a paired bootstrap $95\%$ confidence interval. 

\begin{table}[h]
 \centering
 \caption{Minimum SE (bit/s/Hz) in the simulation setups. Stage~1 is FPC with $\nu=0.5$. The $\%$ of optimum is the median of the per-realization ratio to the SOCP optimum of the same precoder on the $n=150$ subset$^{\dagger}$. The oracle row is an upper envelope and is not deployable. Boldface marks the pre-specified deployable configuration (Stages 1+2 with $T=3$). }
 \label{tab:precoders}
 \footnotesize\setlength{\tabcolsep}{4pt}
 \input{results_part1}
\end{table}

 Table~\ref{tab:fpc_full} shows the FPC allocations without any exchange among CPUs. The best exponent depends on the precoder. For MR and P-MMSE, the best is $\nu=0.5$, while
 for LRZF and LP-MMSE, the best is equal power ($\nu=0$). Channel-inverting allocation ($\nu=-0.5$) is the worst choice for MR and P-MMSE, reaching only $0.23$ and
 $0.76$~bit/s/Hz, respectively.

\begin{table}[h]
 \centering
 \caption{Zero-exchange FPC baselines: median minimum SE (bit/s/Hz) for the exponents of Eq.~\eqref{eq:fpc}, evaluated under each precoder.} % banco completo
 \label{tab:fpc_full}
 \small
 \input{fpc_table}
\end{table}

 The second-stage gain also depends on the precoder. With MR and P-MMSE, three iterations increase the median minimum SE of the Stage-1 allocation by $0.54$ and
 $0.90$~bit/s/Hz, respectively, and also increase the 5th percentile by about $0.5$ and $0.6$~bit/s/Hz. With LRZF and LP-MMSE, the two-stage allocation with $T=3$ is
 indistinguishable from equal power in median and has a lower 5th percentile. For these two precoders, the gain is obtained in the first iteration, as discussed in
 Section~\ref{subsec:convergence_results}.

 Stage~1 is an essential step to guarantee the best results. So the precoder is a dominant factor. With the same exchange, P-MMSE reaches $3.15$~bit/s/Hz, about $0.8$~bit/s/Hz above MR and $0.7$~bit/s/Hz above LP-MMSE (Table~\ref{tab:precoders}). LRZF is the second best, and LP-MMSE and MR are indistinguishable. The SOCP optima follow the same order for the first two, with P-MMSE first and LRZF second. Compared with these optima, the two-stage allocation with $T=3$ reaches between $40\%$ (LP-MMSE) and $48\%$ (P-MMSE).

\begin{figure*}[!t]
 \centering
 \includegraphics[width=0.98\textwidth]{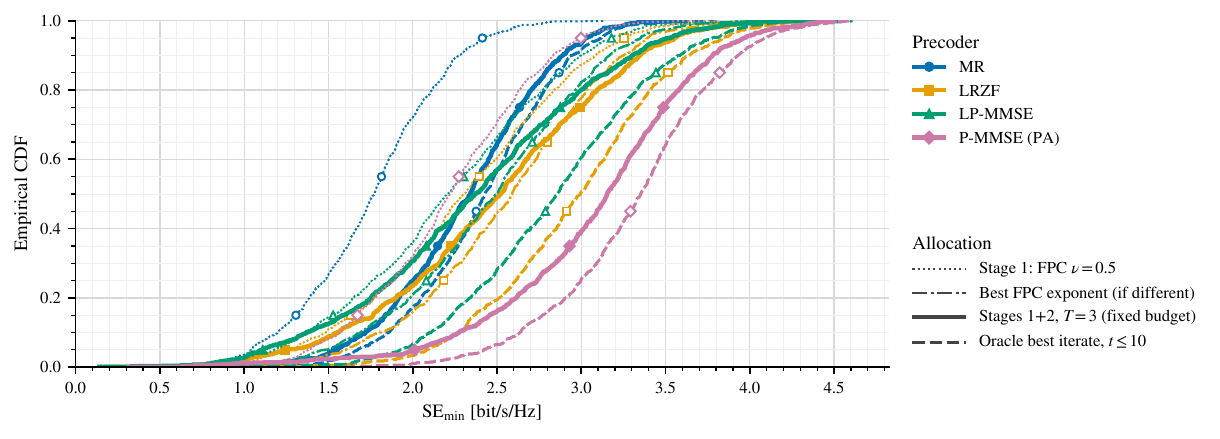}
 \caption{Empirical CDFs of the minimum SE. Stage-1 allocation, best zero-exchange FPC exponent when it differs from Stage~1, two-stage allocation with fixed budget ($T=3$ iterations), and oracle best iterate over $t\le10$.}
 \label{fig:cdf_single}
\end{figure*}

 Figure \ref{fig:cdf_single} shows the CDFs of the minimum SE and also compares the stopping rules. Among the deployable ones, fixed budget is the best choice. Selecting the iterate
 with the largest reconstructed SINR $\ghat$ is worse than fixed budget by $0.18$~bit/s/Hz with LRZF and $0.15$~bit/s/Hz with LP-MMSE. The difference is negligible 
 ($0.02$~bit/s/Hz) with MR and P-MMSE. The oracle best iterate, which is not deployable, lies between $0.06$ and $0.36$~bit/s/Hz above fixed budget, with the difference being larger for
 LRZF and LP-MMSE, whose true SE peaks after the first iteration. Section~\ref{subsec:convergence_results} explains these effects.

\subsection{Convergence} \label{subsec:convergence_results}

\begin{figure*}[h]
  \centering
  \includegraphics[width=0.96\textwidth]{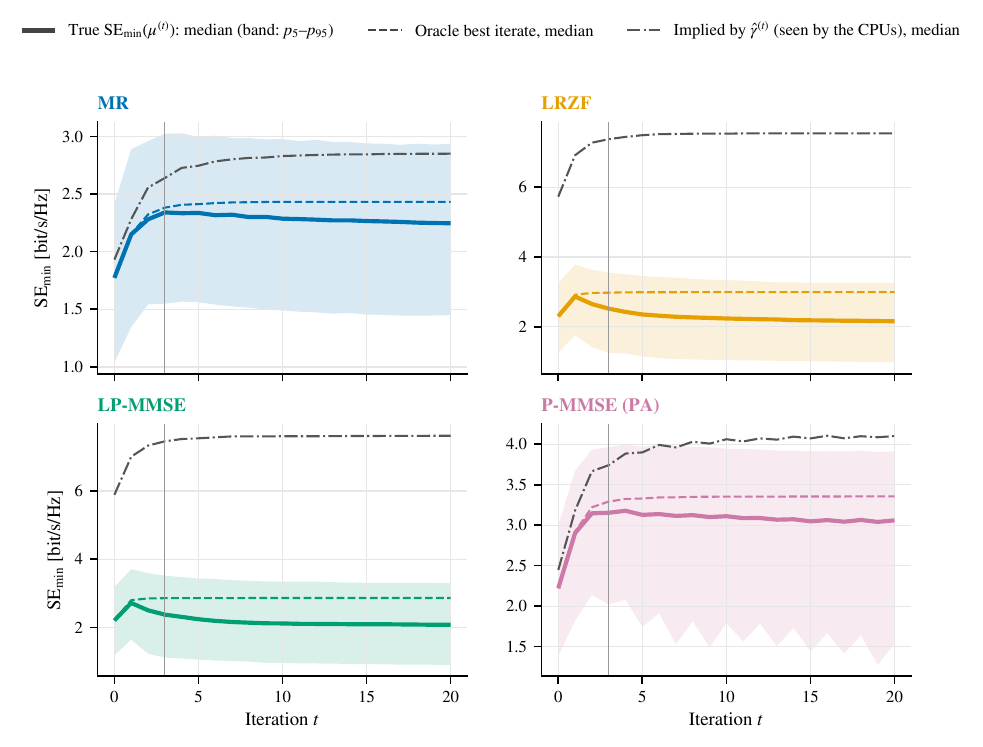}
  \caption{Second-stage trajectories from the Stage-1 allocation, with $20$ iterations executed. Per precoder: true minimum SE of the iterate $\boldsymbol{\mu}^{(t)}$ (median and 5th to 95th percentile band), oracle best iterate (median), and the minimum SE implied by the reconstructed worst-user SINR $\widehat{\gamma}^{(t)}$, which is what the CPUs observe (median). The vertical lines mark $T=3$.}
  \label{fig:rawbest}
 \end{figure*}

 Figure~\ref{fig:rawbest} shows the behavior of the second stage along the iterations. The true minimum SE of $\boldsymbol{\mu}^{(t)}$ increases quickly in the first iterations, reaches its maximum
 at a median iteration of $3$ for MR and P-MMSE and in the first iteration for LRZF and LP-MMSE, and then decreases. In the classical power control of Yates~\cite{Yates1995}, the iteration of a
 standard interference function converges monotonically to its fixed point. Rescaling as a Yates Iteration,Step~(b) alone is such an iteration (Proposition~\ref{prop:yates_step}) and does not
 decrease the reconstructed worst-user SINR (Lemma~\ref{lem:yates}). However, two effects prevent this monotonic behavior in the composite step. First, the per-AP renormalization
 multiplies the amplitudes of the same UE at different APs by different factors, which changes its power-splitting direction; consequently, the interference function changes from one
 iteration to the next, and Yates' result no longer applies (Proposition~\ref{prop:timevarying}). Moreover, the true SINR includes the interference that each AP causes to the UEs it
 does not serve, which is not seen by the rescaling. As a result, a decrease is not rare. Over the $20$ iterations of the $1,000$ samples, i.e., $20,000$ steps per precoder, the true minimum SE decreases in $59.4\%$ of the steps for MR, $74.3\%$ for LRZF, $72.4\%$ for LP-MMSE, and $58.5\%$ for P-MMSE, while only $0.5\%$, $0.5\%$, $0.9\%$, and $0.2\%$ of the runs, respectively, are monotone at $T=20$. The median minimum SE is below the median oracle best iterate by $0.19$ (MR), $0.83$ (LRZF), $0.78$ (LP-MMSE), and $0.30$~bit/s/Hz (P-MMSE), which is the gap between the solid and the oracle curves in Figure~\ref{fig:rawbest}.

 The CPUs cannot see this decrease, because they observe only the reconstructed SINR. Also in Figure~\ref{fig:rawbest}, the minimum SE implied by $\widehat{\gamma}^{(t)}$ keeps increasing while the
 true value decreases. At $T=10$, its median is $7.54$ and $7.60$~bit/s/Hz for LRZF and LP-MMSE, respectively, against true medians of $2.24$ and $2.12$~bit/s/Hz. In fact, it even exceeds the SOCP
 optimum of the same precoder. The reason for this is the masking in Eq.~\eqref{eq:effective_channel_hat}: the reconstructed SINR does not include the interference that an AP causes to the UEs it
 does not serve, and the refinement, by moving power to the weak UEs, increases exactly this interference. LRZF and LP-MMSE suppress almost all the interference inside each AP, so the
 omitted part dominates and the bias is the largest. P-MMSE suppresses the interference over the whole serving cluster of each UE, so less interference is omitted, and the decrease is
 smaller. 

 For this reason, the selection on $\ghat$ chooses late iterates (the median selected iterate is $T=10$) and inherits the decrease, while a small fixed budget stays close to the
 true peak. Table~\ref{tab:budget} shows that the best budget depends on the precoder. For MR and P-MMSE, $T=2$ to $5$ yields similar results, within $0.06$~bit/s/Hz of each other.
 For LRZF and LP-MMSE, a single iteration improves the best FPC exponent by $0.34$ and $0.32$~bit/s/Hz, respectively, reaching $2.87$ and $2.72$~bit/s/Hz, whereas $T{\ge}5$ is worse than not
 iterating at all. Since these budgets were obtained from the same bank, they should be seen as indicative values rather than tuned ones.

 \begin{table}[h]
 \centering
 \caption{Sensitivity to the fixed number of iterations $T$. Part (a) shows the median minimum SE of $\boldsymbol{\mu}^{(T)}$, using the best zero-exchange FPC exponent for each precoder as a reference, with the highest value for each precoder highlighted in boldface. Part (b) shows the paired median gain of $\boldsymbol{\mu}^{(T)}$ relative to the corresponding FPC reference. The pre-specified iteration budget is $T=3$.}
 \label{tab:budget}
 \small\setlength{\tabcolsep}{5pt} \input{budget}
 \end{table}

\subsection{Overhead}\label{subsec:overhead_results}

 Stage~1 is computed locally at each AP, so any inter-CPU exchange comes only from the AllReduce of Stage~2, following the model of Section~\ref{subsec:overhead}. In the simulated
 scenario, with $K=20$ and $U=4$, each CPU sends $2K^2-K=780$ reals per iteration, which yields $U(U-1)(2K^2-K)=9,360$ reals throughout the whole network. With the fixed budget $T=3$,
 the total exchange is $28,080$ reals per coherence block, becoming $9,360$ reals for $T=1$, the best budget for LRZF and LP-MMSE (Table~\ref{tab:budget}). 
 
 The centralized SOCP benchmark, solved on a single CPU, requires a smaller upload in the same scenario, between $8,200$ and $16,200$ reals per coherence block, depending on whether it is
 the effective channels $g_{l,k,i}$ of every served link toward all UEs that get sent or the raw channel estimates of all AP-UE pairs, plus the returned allocation. Either case
 requires channel information of UEs that AP~$l$ does not serve, which is not available in the scalable estimation model.
 
 The computational cost is also very different: about $7.1\times10^{4}$ flops per coherence block for the proposed scheme with $T=3$, versus $9.7\times10^{9}$ flops for the SOCP bisection. In our implementation, this corresponds to $1.2$~ms versus $1.4$ to $1.8$~s per coherence block.
 
 Finally, the information exchange of the proposed scheme does not depend on $L$, $N$, or on the precoder, since the precoder changes only the effective channels and not the size of the
 aggregates. In contrast, the upload of the centralized solution grows with the number of AP-UE links. Therefore, the centralized upload is smaller only for small networks, and the
 advantage of the proposed scheme increases as APs are added to the network.

% \begin{table}[!t]
% \centering
% \caption{Inter-CPU exchange of Stage~2 for $K=20$ and $U=4$ (real scalars, peer-to-peer AllReduce; Stage~1 exchanges nothing.}
% \label{tab:overhead}
% \small
% \input{overhead}
% \end{table}

\subsection{Stage-1 Analysis}
\begin{figure*}[h!]
 \centering
 \includegraphics[width=0.96\textwidth]{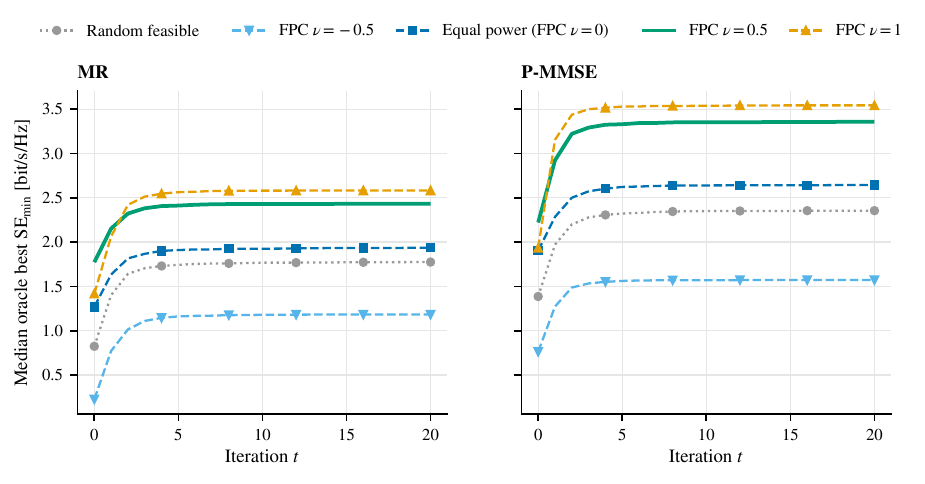}
 \caption{Initialization study on the $1,000$-sample bank for MR (left) and P-MMSE (right): median oracle best iterate of the minimum SE versus iteration for five starting
 allocations.}
 \label{fig:init}
 \end{figure*}

Theorem~\ref{thm:output} holds for every feasible start, but the level reached by the second stage depends on initialization. Figure~\ref{fig:init} shows this dependence for five
 starts: a random feasible allocation and four FPC exponents. We consider MR and P-MMSE, which are the precoders with the lowest and the highest minimum SE in Table~\ref{tab:precoders}, respectively.

 For those same two precoders, all starts converge quickly, reaching $99\%$ of their final oracle values within a median of $3$ to $4$ iterations. However, those values are different depending on the precoder. 
 With MR, the median oracle best iterate goes from $1.18$ (FPC $\nu=-0.5$) to $2.58$~bit/s/Hz (FPC $\nu=1$), and with P-MMSE, from $1.57$ to $3.54$~bit/s/Hz. Channel-proportional
 starts ($\nu\ge0.5$) are the best for both precoders, with $\nu=1$ being better than $\nu=0.5$ by only $0.13$~bit/s/Hz with MR and by $0.14$~bit/s/Hz with P-MMSE. We henceforth keep
 $\nu=0.5$ for comparability across precoders. Since the second stage converges within a few iterations from every start, the first stage determines the final level, and a
 channel-proportional FPC, which requires no exchange, is the best choice.

 \begin{figure}[!ht]
 \centering
 \includegraphics[width=0.8\columnwidth]{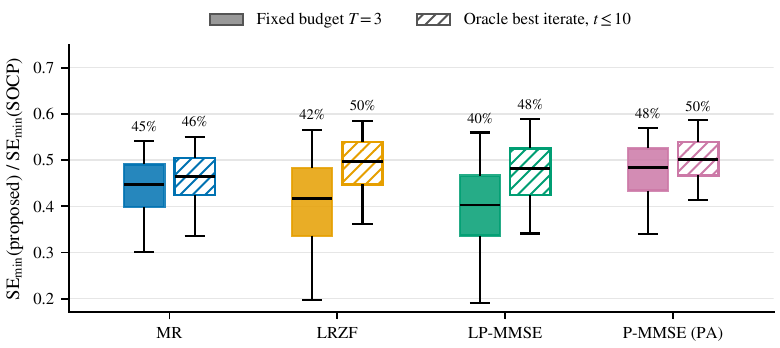} 
 \caption{Ratio between the minimum SE of the two-stage allocation and the SOCP optimum of the same precoder on the $n=150$ subset$^{\dagger}$, for the fixed budget $T=3$
 (filled) and the oracle best iterate over $t\le10$ (hatched). Boxes span the interquartile range, the black lines mark the medians (values printed above), and whiskers span $p_5$ to
 $p_{95}$.}
 \label{fig:ratio}
 \end{figure}

\begin{figure}[h!]
 \centering
 \includegraphics[width=\linewidth]{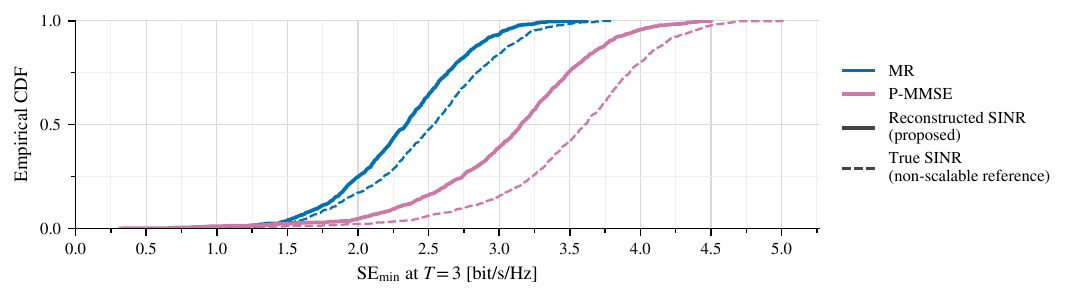}
 \caption{Second stage driven by the reconstructed SINR (solid, proposed) and by the true SINR from the full tensor $\mathbf{G}$ (dashed, non-scalable reference), for MR and
 P-MMSE, from FPC with $\nu=0.5$ and stopped at $T=3$. Both CDFs show the true minimum SE, and the rest of the algorithm is identical, so the gap is due only to the interference
 that each AP causes to the UEs it does not serve. The dashed curve is not the optimum, which is given by the SOCP benchmark.}
 \label{fig:distcent}
 \end{figure}

 Figure~\ref{fig:ratio} shows, for each precoder, the distribution of the ratio between the minimum SE of the proposed allocation and the SOCP optimum of the same precoder. Even the
 best configuration, based on P-MMSE, reaches only $48\%$ of its optimum with $T=3$ and $50\%$ with the oracle best iterate. Two factors can explain this gap to the centralized optimum: the
 information constraint, since the algorithm uses the reconstructed SINR, and the structure of the update, which rescales the columns of $\boldsymbol{\mu}$ and renormalizes its rows but never
 optimizes the power-splitting directions. To separate them, Figure~\ref{fig:distcent} refers to running the same algorithm from the same starts, but driven by the true SINR computed from the full
 tensor $\mathbf{G}$, which is a non-scalable reference.

 With the true SINR, the median minimum SE at $T=3$ increases by $0.13$~bit/s/Hz with MR and $0.39$~bit/s/Hz with P-MMSE, and the median oracle best iterate by $0.20$ and
 $0.38$~bit/s/Hz, respectively. Even so, this non-scalable version reaches only $49\%$ (MR) and $55\%$ (P-MMSE) of the SOCP optimum with $T=3$, and $52\%$ and $57\%$ with the oracle
 best iterate, against $45\%$ and $48\%$ of the proposed allocation with $T=3$. Hence, the information constraint explains only a small part of the difference to the optimum: these
 gains are less than one fifth of the distance between the oracle best iterate and the optimum ($2.93$ and $3.32$~bit/s/Hz for MR and P-MMSE). The largest part of the gap comes from
 the fixed power-splitting directions, which constitute the part of the dynamics not covered by the theory (Proposition~\ref{prop:timevarying}).

\subsection{Pilot Contamination} \label{subsec:contam}

 In the main experiments, perfect channel estimation is considered. However, the interference-suppressing precoders are built from channel estimates, so their advantage could depend 
 on this assumption. To evaluate this, the number of pilots is reduced in some experiments, resulting in $\tau_\mathrm{p}\in\{20,10,5\}$, i.e., orthogonal pilots and then $2\times$ and $4\times$ pilot reuse. In these further 
 experiments, we use only the first $300$ samples of the bank. At each level, the channels are estimated by MMSE and the precoders are computed from these estimates; LP-MMSE and 
 P-MMSE also use the resulting error covariances. The Stage-1 allocation and the Stage-2 iterations are computed from these estimates. The allocation with $T=3$ is 
 evaluated twice: on the estimated channel (``est.''), which is what the CPUs observe, and on the true channel (``true''), which is the performance actually delivered. Table~\ref{tab:contam} 
 shows the resulting minimum SE.

 \begin{table}[!ht]
 \centering
 \caption{Minimum SE (bit/s/Hz) under pilot contamination, $n=300$ samples per level, FPC with $\nu=0.5$ starts, fixed budget $T=3$. ``est.'': allocation evaluated on the
 estimated channel (observed locally by CPU); ``true'': same allocation and precoder evaluated on the true channel.}
 \label{tab:contam}
 \small
 \input{table_contam_v3}
 \end{table}
 
\begin{figure*}[!ht]
 \centering
 \includegraphics[width=0.85\textwidth]{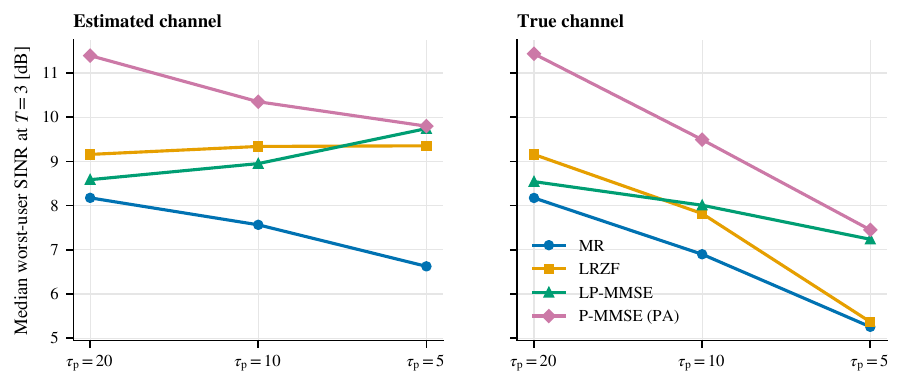}
 \caption{Median worst-user SINR (dB, without the pre-log) of the allocation with $T=3$ versus the number of pilots, per precoder, evaluated on the estimated channel (left) and
 on the true channel (right).}
 \label{fig:contam}
 \end{figure*}

 Reducing $\tau_\mathrm{p}$ has two opposite effects on the SE. On the one hand, more UEs share the same pilot, which increases the contamination and reduces the SINR. On the other hand, fewer
 symbols are used for training, so the pre-log $\kappa=(\tau_\mathrm{c}-\tau_\mathrm{p})/\tau_\mathrm{c}$ in Eq.~\eqref{eq:se_min} increases from $0.80$ to $0.90$ to $0.95$, which increases the SE. In
 Table~\ref{tab:contam}, these two effects are mixed: for instance, with MR, the SE on the estimated channel increases from $2.34$ to $2.47$~bit/s/Hz when $\tau_\mathrm{p}$ goes from $20$ to
 $10$, which is due only to the larger pre-log. For this reason, Figure~\ref{fig:contam} shows the median worst-user SINR in dB, without the pre-log, which isolates the effect of the
 contamination.

 With orthogonal pilots, the two evaluations agree within $0.02$~bit/s/Hz at the median for every precoder, which supports the perfect-estimation assumption of the main experiments.
 
 %As the contamination increases, they are both severely impaired. On the estimated channel, the worst-user SINR decreases by at most $1.6$~dB, and even increases for LRZF and LP-MMSE. On the true channel, however, it decreases for every precoder: at $\tau_\mathrm{p}=5$, by $2.9$~dB (MR), $3.8$~dB (LRZF), $1.3$~dB (LP-MMSE), and $4.0$~dB (P-MMSE), compared with orthogonal pilots. The precoder LRZF, which does not consider the estimation errors, is the most affected: at $\tau_\mathrm{p}=5$, it observes $3.10$~bit/s/Hz but delivers only $2.04$~bit/s/Hz, which is no better than MR ($2.02$~bit/s/Hz). LP-MMSE, which differs from LRZF mainly through the error covariances, is the least affected and delivers $2.52$~bit/s/Hz, close to P-MMSE ($2.58$~bit/s/Hz). 

 As the contamination increases, the two evaluations diverge. On the estimated channel, the worst-user SINR decreases for MR and P-MMSE, by at most $1.6$~dB, but increases for LRZF and LP-MMSE. On the true channel, however, it decreases for every precoder: from $\tau_\mathrm{p}=20$ to $\tau_\mathrm{p}=5$, by $4.0$~dB (P-MMSE), $3.8$~dB (LRZF), $2.9$~dB (MR), and $1.3$~dB (LP-MMSE). LP-MMSE is therefore the most robust in terms of this degradation. LRZF shows the largest mismatch between what is observed and what is delivered: at $\tau_\mathrm{p}=5$, its median minimum SE is $3.10$~bit/s/Hz on the estimated channel but only $2.04$~bit/s/Hz on the true one, close to MR ($2.02$~bit/s/Hz). Under the same conditions, LP-MMSE delivers $2.52$~bit/s/Hz, close to P-MMSE ($2.58$~bit/s/Hz). 

 P-MMSE remains the best precoder on the true channel at every level, but its advantage decreases from $0.55$~bit/s/Hz over LRZF with orthogonal pilots to
 $0.06$~bit/s/Hz over LP-MMSE at $\tau_\mathrm{p}=5$. Therefore, the performance under contamination must be evaluated on the true channel. With strong pilot reuse, the local precoder
 that considers the estimation errors is a competitive alternative to cluster-level processing.

\section{Conclusion}\label{sec:conc}
 This paper proposed a two-stage max-min power allocation for multi-CPU CF-mMIMO, in which the CPUs exchange only aggregate information. The first stage is computed locally at each AP from its own LSFCs, without any information exchange. The second stage is a distributed iteration in which each CPU sends out its local amplitude matrix, with $2K^2-K$ reals, through one AllReduce per iteration, so the exchange depends on the number of UEs and CPUs. We showed that the sum of these local matrices reconstructs exactly the SINR available from the local channel estimates, and that no one-shot protocol correct for every association can use fewer reals. A rescaling step, in fact a Yates iteration, is applied toward the current worst-user SINR and does not decrease the reconstructed worst-user SINR. The constraints imposed by our scenario require an additional normalization step, which changes the power-splitting directions and makes the overall algorithm non-monotonic. Even so, every iterate is feasible and bounded by the optimum of its precoder, which we computed by SOCP bisection for MR, LRZF, LP-MMSE, and P-MMSE.

 On our dataset and with $1,000$ realizations, three iterations of the second stage improve the local allocation by $0.54$~bit/s/Hz with MR and $0.90$~bit/s/Hz with P-MMSE, which reaches
 $3.15$~bit/s/Hz, $48\%$ of its SOCP optimum. The precoder is the dominant factor, and the channel-proportional FPC is the best first stage, with no need for any exchange. Since the
 reconstructed SINR does not include the interference that each AP causes to the UEs it does not serve, it keeps increasing while the true minimum SE peaks after one to three
 iterations and then decreases. Therefore, a small fixed number of iterations, chosen per precoder, is the best deployable stopping rule. The remaining gap to the optimum is mainly
 due to the fixed power-splitting directions, not to the information constraint, since using the true SINR recovers only $0.20$ to $0.38$~bit/s/Hz, less than one fifth of the gap.
 Under pilot contamination, P-MMSE remains the best precoder on the true channel, but LP-MMSE, which considers the estimation errors, becomes a competitive alternative. Future work
 includes compensating the bias of the reconstructed SINR with large-scale statistics of the unobserved links and optimizing the power-splitting directions within the same exchange.

\section*{Acknowledgments}
This work was supported in part by Brasil 6G Project under Grant 01245.020548/2021-07, in part by RNP and MCTI. The work of Jonathan N. Gois was supported in part by the Conselho Nacional de Desenvolvimento Cient\'ifico e Tecnol\'ogico (CNPq) under Grant 403327/2025-3 and in part by the Universidade Federal de Ciência e Inovação do Rio de Janeiro (UFCI-RJ). The work of Jos\'e F. de Rezende was supported by the Project SAMURAI (MCTIC/CGI.br/FAPESP) under Grant 2020/05127-2 and by the Project SFI2 (MCTIC/CGI.br/FAPESP) under Grant 2018/23097-3. The work of Valmir C. Barbosa was supported by the CNPq and the Funda\c{c}\~ao Carlos Chagas Filho de Amparo \`a Pesquisa do Estado do Rio de Janeiro.

\bibliographystyle{elsarticle-num}
\bibliography{twoStagePA}

\end{document}

%% file: results_part1.tex
\begin{tabular}{llrrrrr}
\toprule
Precoder & Allocation & $p_5$ & median & $p_{95}$ & 95\%~CI (median) & \%~of optimum\\
\midrule
MR & Stage 1 only: FPC $\nu{=}0.5$ (no exchange) & 1.039 & 1.773 & 2.414 & $[1.735,\,1.799]$ & 34.6\\
 & \textbf{Stages 1+2, fixed budget, $T{=}3$} & 1.549 & 2.340 & 3.022 & $[2.288,\,2.368]$ & 44.7\\
 & Stages 1+2, selection on $\widehat{\gamma}$, $T{=}10$ & 1.505 & 2.296 & 2.981 & $[2.258,\,2.328]$ & 43.1\\
 & Stages 1+2, oracle best iterate, $T{=}10$ & 1.673 & 2.431 & 3.119 & $[2.399,\,2.466]$ & 46.5\\
 & SOCP optimum$^{\dagger}$ & 4.167 & 5.365 & 6.085 & $[5.300,\,5.438]$ & 100.0\\
\midrule
LRZF & Stage 1 only: FPC $\nu{=}0.5$ (no exchange) & 1.263 & 2.305 & 3.254 & $[2.245,\,2.352]$ & 38.8\\
 & Best FPC exponent, $\nu{=}0$ (no exchange) & 1.594 & 2.590 & 3.392 & $[2.548,\,2.627]$ & 42.6\\
 & \textbf{Stages 1+2, fixed budget, $T{=}3$} & 1.258 & 2.522 & 3.555 & $[2.460,\,2.557]$ & 41.6\\
 & Stages 1+2, selection on $\widehat{\gamma}$, $T{=}10$ & 1.067 & 2.279 & 3.397 & $[2.232,\,2.335]$ & 38.2\\
 & Stages 1+2, oracle best iterate, $T{=}10$ & 2.080 & 2.994 & 3.839 & $[2.941,\,3.038]$ & 49.8\\
 & SOCP optimum$^{\dagger}$ & 4.786 & 6.028 & 6.914 & $[5.947,\,6.093]$ & 100.0\\
\midrule
LP-MMSE & Stage 1 only: FPC $\nu{=}0.5$ (no exchange) & 1.178 & 2.203 & 3.180 & $[2.154,\,2.260]$ & 37.3\\
 & Best FPC exponent, $\nu{=}0$ (no exchange) & 1.479 & 2.497 & 3.352 & $[2.434,\,2.534]$ & 41.6\\
 & \textbf{Stages 1+2, fixed budget, $T{=}3$} & 1.111 & 2.372 & 3.513 & $[2.305,\,2.435]$ & 40.3\\
 & Stages 1+2, selection on $\widehat{\gamma}$, $T{=}10$ & 1.009 & 2.177 & 3.400 & $[2.104,\,2.231]$ & 37.7\\
 & Stages 1+2, oracle best iterate, $T{=}10$ & 1.936 & 2.859 & 3.777 & $[2.814,\,2.895]$ & 48.2\\
 & SOCP optimum$^{\dagger}$ & 4.701 & 5.947 & 6.844 & $[5.885,\,6.025]$ & 100.0\\
\midrule
P-MMSE (PA) & Stage 1 only: FPC $\nu{=}0.5$ (no exchange) & 1.383 & 2.221 & 2.998 & $[2.178,\,2.261]$ & 34.1\\
 & \textbf{Stages 1+2, fixed budget, $T{=}3$} & 2.022 & 3.153 & 3.964 & $[3.120,\,3.197]$ & 48.5\\
 & Stages 1+2, selection on $\widehat{\gamma}$, $T{=}10$ & 2.163 & 3.162 & 3.992 & $[3.122,\,3.204]$ & 48.2\\
 & Stages 1+2, oracle best iterate, $T{=}10$ & 2.421 & 3.353 & 4.089 & $[3.319,\,3.392]$ & 50.2\\
 & SOCP optimum$^{\dagger}$ & 5.526 & 6.670 & 7.389 & $[6.573,\,6.734]$ & 100.0\\
\bottomrule
\end{tabular}

%% file: fpc_table.tex
\begin{tabular}{lrrrr}
\toprule
Precoder & $\nu{=}-0.5$ & $\nu{=}0$ & $\nu{=}0.5$ & $\nu{=}1$\\
\midrule
MR & 0.226 & 1.270 & 1.773 & 1.417\\
LRZF & 2.446 & 2.590 &2.305 & 1.972\\
LP-MMSE & 2.347 & 2.497 & 2.203 & 1.877\\
P-MMSE (PA) & 0.764 & 1.903 & 2.221 & 1.935\\
\bottomrule
\end{tabular}

%% file: budget.tex
\begin{tabular}{llrrrrr}
\toprule
 & No exchange & \multicolumn{5}{c}{Stage 2 iterations $T$ (start: FPC $\nu{=}0.5$)}\\
\cmidrule(lr){2-2}\cmidrule(lr){3-7}
Precoder & Best FPC & 1 & 2 & 3 & 5 & 10\\
\midrule
\multicolumn{7}{l}{\textit{(a) Median minimum SE [bit/s/Hz]}}\\
MR & 1.773 ($\nu{=}0.5$) & 2.150 & 2.280 & \textbf{2.340} & 2.336 & 2.286\\
LRZF & 2.590 ($\nu{=}0$) & \textbf{2.869} & 2.654 & 2.522 & 2.356 & 2.240\\
LP-MMSE & 2.497 ($\nu{=}0$) & \textbf{2.716} & 2.500 & 2.372 & 2.238 & 2.115\\
P-MMSE (PA) & 2.221 ($\nu{=}0.5$) & 2.902 & 3.147 & \textbf{3.153} & 3.128 & 3.111\\
\midrule
\multicolumn{7}{l}{\textit{(b) Change over the best FPC, paired median [bit/s/Hz]}}\\
MR & ref. & $+0.36$ & $+0.50$ & $+0.54$ & $+0.56$ & $+0.52$\\
LRZF & ref. & $+0.34$ & $+0.17$ & $+0.02$ & $-0.13$ & $-0.26$\\
LP-MMSE & ref. & $+0.32$ & $+0.11$ & $0.00$ & $-0.13$ & $-0.23$\\
P-MMSE (PA) & ref. & $+0.65$ & $+0.89$ & $+0.90$ & $+0.90$ & $+0.87$\\
\bottomrule
\end{tabular}

%% file: table_contam_v3.tex
\begin{tabular}{llrrrrrr}
\toprule
 & & \multicolumn{2}{c}{$\tau_\mathrm{p}{=}20$ (orth.)} & \multicolumn{2}{c}{$\tau_\mathrm{p}{=}10$} & \multicolumn{2}{c}{$\tau_\mathrm{p}{=}5$}\\
Precoder & Eval. & $p_5$ & median & $p_5$ & median & $p_5$ & median\\
\midrule
MR & est. & 1.572 & 2.336 & 1.433 & 2.472 & 1.389 & 2.361\\
 & true & 1.572 & 2.336 & 1.249 & 2.304 & 1.086 & 2.017\\
\midrule
LRZF & est. & 1.319 & 2.566 & 1.454 & 2.935 & 1.389 & 3.102\\
 & true & 1.320 & 2.566 & 0.923 & 2.536 & 0.690 & 2.044\\
\midrule
LP-MMSE & est. & 1.262 & 2.432 & 1.454 & 2.832 & 1.546 & 3.213\\
 & true & 1.247 & 2.421 & 1.112 & 2.585 & 1.034 & 2.522\\
\midrule
P-MMSE (PA) & est. & 1.999 & 3.108 & 1.742 & 3.209 & 1.643 & 3.228\\
 & true & 1.994 & 3.118 & 1.533 & 2.976 & 1.350 & 2.578\\
\bottomrule
\end{tabular}

%% file: twoStagePA.bib
@article{gois2026,
  title={Unsupervised Dynamic Cooperation Clustering in Cell-Free Massive {MIMO} with Multiple {CPUs}},
  author={J. N. Gois and W. L. Passos and M. W. R. {da Silva} and J. F. {de Rezende} and V. C. Barbosa},
  journal={IEEE Wireless Communications Letters},
  year={2026},
  publisher={IEEE},
  volume = {15},
  pages = {3601--3605},
  doi = {10.1109/LWC.2026.3701874}
}

@article{Mobini2025,
  author={ Zahra Mobini and Ahmet Hasim Gokceoglu and  Li Wang and Gunnar Peters and Hyundong Shin and Hien Quoc Ngo},
   journal={IEEE Transactions on Wireless Communications}, 
  title={Cluster-Wise Processing in Fronthaul-Aware Cell-Free Massive {MIMO} Systems}, 
  year={2026},
  volume={25},
  number={},
  pages={6240-6254},
  doi={10.1109/TWC.2025.3624199}
}

@article{Ajmal2025,
  author={Ajmal, Mahnoor and Tariq, Muhammad Ashar and Saad, Malik Muhammad and Kim, Sunghyun and Kim, Dongkyun},
  journal={IEEE Transactions on Vehicular Technology}, 
  title={Scalable Cell-Free Massive {MIMO} Networks Using Resource-Optimized Backhaul and {PSO}-Driven Fronthaul Clustering}, 
  year={2025},
  volume={74},
  pages={1153--1168},
  doi={10.1109/TVT.2024.3465458}
}

@article{Ndimumahoro2025,
   author = {Faurdoir Ndimumahoro and Koji Ishibashi},
   doi = {10.1109/ACCESS.2025.3571649},
   issn = {21693536},
   journal = {IEEE Access},
   pages = {90034-90051},
   title = {Cooperative Detection for Cell-Free Massive {MIMO} With Multiple Central Processing Units Under Backhaul Capacity Limitation},
   volume = {13},
   year = {2025}
}

@article{Li2025,
   author = {Feiyang Li and Qiang Sun and Jiayi Zhang and Cunhua Pan and Kai Kit Wong},
   issn = {15580660},
   journal = {IEEE Transactions on Mobile Computing},
     volume={25},
   pages={2986-3000},
    doi={10.1109/TMC.2025.3611133},
   title = {Multiple {CPUs} Cooperation for {CF} Massive {MIMO} With {MmWave} Fronthaul and Backhaul},
   year = {2025},
}

@book{Munkres2025,
  title={Elements of Algebraic Topology},
  author={Munkres, James R and Krantz, Steven G and Parks, Harold R},
  year={2025},
  publisher={CRC press},
  address={Boca Raton, FL, USA}
}

@article{Kim2024,
   author = {Soohyeong Kim and Seyoung Ahn and Joohan Park and Jiseung Youn and Yongseok Kwon and Sunghyun Cho},
   doi = {10.1109/twc.2024.3405585},
   issn = {15361276},
   issue = {11},
   journal = {IEEE Transactions on Wireless Communications},
   pages = {13904-13919},
   title = {{CPU}-Cooperative Power Control Scheme for Scalable Cell-Free Massive {MIMO} Systems},
   volume = {23},
   year = {2024},
}

@article{Freitas2024,
   author = {Marx M. M. Freitas and Daynara D. Souza and A. L. P. Fernandes and Daniel B. Da Costa and André Mendes Cavalcante and Luca Valcarenghi and João C. Weyl Albuquerque Costa},
   doi = {10.1109/twc.2024.3491153},
   issn = {15361276},
   journal = {IEEE Transactions on Wireless Communications},
   pages = {19933-19949},
   title = {Scalable User-Centric Distributed Massive {MIMO} Systems With Restricted Processing Capacity},
   volume = {23},
   year = {2024}
}

@article{Lai2024,
   author={Lai, Phu and Xiang, Wei and Lukito, William Damario and Phan, Khoa Tran and Cheng, Peng and Liu, Chang and Mao, Guoqiang},
  journal={IEEE Transactions on Vehicular Technology}, 
  title={Hybrid Network- and User-Centric Scalable Cell-Free Massive {MIMO} for Fronthaul Signaling Minimization}, 
  year={2025},
  volume={74},
  pages={8309-8314},
  doi={10.1109/TVT.2024.3456114}
}

@article{ClusteringBackhaul2024,
   author = {Ito, Masaaki and Fukue, Shuto and Ando, Kengo and Kanno, Issei and Yamazaki, Kosuke and Ishibashi, Koji},
   doi = {10.1109/access.2023.3346903},
   issn = {21693536},
   journal = {IEEE Access},
   pages = {382--395},
   title = {Clustering and Beamforming for User-Centric Cell-Free Massive {MIMO} With Backhaul Capacity Limitation},
   volume = {12},
   number={},
   year = {2024}
}

@article{Liu2024,
   author = {Liu, Ziheng and Zhang, Jiayi and Liu, Zhilong and Ng, Derrick Wing Kwan and Ai, Bo},
   doi = {10.1109/tcomm.2024.3415596},
   issn = {15580857},
   issue = {12},
   journal = {IEEE Transactions on Communications},
   pages = {7772-7786},
   title = {Joint Cooperative Clustering and Power Control for Energy-Efficient Cell-Free {XL-MIMO} With Multi-Agent Reinforcement Learning},
   volume = {72},
   year = {2024}
}

@article{Hao2024,
   author = {Hao, Chongzheng and Vu, Tung Thanh and Ngo, Hien Quoc and Dao, Minh N. and Dang, Xiaoyu and Wang, Chenghua and Matthaiou, Michail},
   doi = {10.1109/jiot.2024.3351633},
   issn = {23274662},
   issue = {9},
   journal = {IEEE Internet of Things Journal},
   pages = {15823-15841},
   title = {Joint User Association and Power Control for Cell-Free Massive {MIMO}},
   volume = {11},
   year = {2024}
}

@article{Demir2023_ORAN,
   author = {{Ö. T. Demir} and M. Masoudi and E. Björnson and C. Cavdar},
   doi = {10.1109/jsac.2023.3336187},
   issn = {15580008},
   issue = {2},
   journal = {IEEE Journal on Selected Areas in Communications},
   pages = {356-372},
   title = {Cell-Free Massive {MIMO} in {O-RAN}: Energy-Aware Joint Orchestration of Cloud, Fronthaul, and Radio Resources},
   volume = {42},
   year = {2024}
}

@article{Wang2025,
   author = {Wang, Guangchen and Cheng, Peng and Chen, Zhuo and Vucetic, Branka and Li, Yonghui},
   doi = {10.1109/tsp.2024.3411800},
   issn = {1053587X},
   issue = {1},
   journal = {IEEE Transactions on Signal Processing},
   pages = {2751-2766},
   title = {Green Cell-Free Massive {MIMO}: An Optimization Embedded Deep Reinforcement Learning Approach},
   volume = {72},
   year = {2024}
}

@article{Li2022_HGNN,
   author = {Li, Bohan and Yang, Lie-Liang and Maunder, Robert G. and Sun, Songlin and Xiao, Pei},
   doi = {10.1109/twc.2023.3284263},
   issn = {15361276},
   issue = {2},
   journal = {IEEE Transactions on Wireless Communications},
   pages = {962-977},
   title = {Heterogeneous Graph Neural Network for Power Allocation in Multicarrier-Division Duplex Cell-Free Massive {MIMO} Systems},
   volume = {23},
   year = {2024}
}

@article{Ajmal2024,
   author = {Mahnoor Ajmal and Ayesha Siddiqa and Bomi Jeong and Junho Seo and Dongkyun Kim},
   doi = {10.1016/j.icte.2023.10.007},
   issn = {24059595},
   issue = {1},
   journal = {ICT Express},
   pages = {194-212},
   title = {Cell-Free Massive Multiple-Input Multiple-Output Challenges and Opportunities: A Survey},
   volume = {10},
   year = {2024}
}

@article{Ngo2024,
   author = {Hien Quoc Ngo and Giovanni Interdonato and Erik G. Larsson and Giuseppe Caire and Jeffrey G. Andrews},
   doi = {10.1109/JPROC.2024.3393514},
   issn = {15582256},
   issue = {7},
   journal = {Proceedings of the IEEE},
   pages = {805-831},
   title = {Ultradense Cell-Free Massive {MIMO} for {6G}: Technical Overview and Open Questions},
   volume = {112},
   year = {2024}
}

@inproceedings{Shin2024,
   author = {Shin, Kyungho and Choi, Yoonju and Song, Hyoungkyu},
   doi = {10.1145/3665026.3665051},
   booktitle = {9th International Conference on Multimedia and Image Processing},
   title = {Clustering Method for Reducing Backhaul Signaling Requirements among {CPUs} in Cell-Free {MIMO} Multiple {CPUs} System},
   pages={161--165},
   year = {2024}
}

@article{Rajapaksha2023,
   author = {Rajapaksha, Nuwanthika and Manosha, K. B. Shashika and Rajatheva, Nandana and Latva-aho, Matti},
   doi = {10.1109/lwc.2023.3265348},
   issn = {21622337},
   issue = {6},
   journal = {IEEE Wireless Communications Letters},
   pages = {1159-1163},
   title = {Unsupervised Learning-Based Joint Power Control and Fronthaul Capacity Allocation in Cell-Free Massive {MIMO} With Hardware Impairments},
   volume = {12},
   year = {2023},
}

@article{Ikami2023,
   author = {Ikami, Akio and Aihara, Naoki and Tsukamoto, Yu and Murakami, Takahide and Shinbo, Hiroyuki},
   doi = {10.1109/access.2023.3311508},
   issn = {21693536},
   journal = {IEEE Access},
   pages = {95267-95277},
   title = {Cooperation Method Between {CPUs} in Large-Scale Cell-Free Massive {MIMO} for User-Centric {RAN}},
   volume = {11},
   year = {2023},
  number = {}
}

@inproceedings{Freitas2023,
   author = {Marx M. M. Freitas and Daynara D. Souza and A. L. P. Fernandes and Daniel B. {da Costa} and André Mendes Cavalcante and Luca Valcarenghi and João C. Weyl Albuquerque Costa},
   doi = {10.1109/ICC45041.2023.10279694},
   isbn = {9781538674628},
   booktitle = {IEEE International Conference on Communications},
   pages = {4298-4304},
   title = {Scalable User-Centric Distributed Massive {MIMO} Systems with Limited Processing Capacity},
   year = {2023}
}

@inproceedings{Kim2023_revisting,
   author = {Kim, Soohyeong and Ahn, Seyoung and Park, Joohan and Youn, Jiseung and Kwon, Yongseok and Cho, Sunghyun},
   doi = {10.1109/ICC45041.2023.10278617},
   isbn = {9781538674628},
   booktitle = {IEEE International Conference on Communications},
   pages = {1022-1028},
   title = {Revisiting the Coverage Boundary of Multi-{CPU} Cell-Free Massive {MIMO}: {CPU} Cooperation Aspect},
   year = {2023}
}

@article{Femenias2023another,
  author  = {Femenias, Guillem and Riera-Palou, Felip and Björnson, Emil},
  title   = {Another Twist to the Scalability in Cell-Free Massive {MIMO} Networks},
  journal = {IEEE Transactions on Communications},
  volume  = {71},
  pages   = {6793--6804},
  year    = {2023},
  doi     = {10.1109/TCOMM.2023.3305531}
}

@article{Li2022,
   author = {Feiyang Li and Qiang Sun and Xiaodi Ji and Xiaomin Chen},
   doi = {10.3390/math10111900},
   issn = {22277390},
   pages = {1900},
   journal = {Mathematics},
   title = {Scalable Cell-Free Massive {MIMO} with Multiple {CPUs}},
   volume = {10},
   year = {2022}
}

@article{Zaher2022,
   author = {M. Zaher and {Ö. T. Demir} and E. Björnson  and M. Petrova},
   doi = {10.1109/twc.2022.3192203},
   issn = {15361276},
   issue = {1},
   journal = {IEEE Transactions on Wireless Communications},
   pages = {174-188},
   title = {Learning-Based Downlink Power Allocation in Cell-Free Massive {MIMO} Systems},
   volume = {22},
   year = {2023}
}

@book{strang2022introduction,
  title={Introduction to Linear Algebra},
  author={Strang, Gilbert},
  year={2022},
  publisher={SIAM},
  address={Philadelphia, PA, USA}
}

@article{Elhoushy2022,
  author  = {Elhoushy, Salah and Ibrahim, Mohamed and Hamouda, Walaa},
  title   = {Cell-Free Massive {MIMO}: A Survey},
  journal = {IEEE Communications Surveys \& Tutorials},
  year    = {2022},
  volume  = {24},
  pages   = {492--523},
  doi     = {10.1109/COMST.2021.3123267}
}

@article{Ranjbar2022,
  author  = {Ranjbar, Vida and Girycki, Adam and Rahman, Md Arifur and Pollin, Sofie and Moonen, Marc and Vinogradov, Evgenii},
  title   = {Cell-Free {mMIMO} Support in the {O-RAN} Architecture: A {PHY} Layer Perspective for {5G} and Beyond Networks},
  journal = {IEEE Communications Standards Magazine},
  year    = {2022},
  volume  = {6},
  number  = {1},
  pages   = {28--34},
  doi     = {10.1109/MCOMSTD.0001.2100067}
}

@article{Miretti2022,
  author  = {Miretti, Lorenzo and Björnson, Emil and Gesbert, David},
  title   = {Team {MMSE} Precoding With Applications to Cell-Free Massive {MIMO}},
  journal = {IEEE Transactions on Wireless Communications},
  year    = {2022},
  volume  = {21},
  pages   = {6242--6255},
  doi     = {10.1109/TWC.2022.3147895}
}

@article{Ammar2021_survey,
   author = {Ammar, Hussein and Adve, Raviraj and Shahbazpanahi, Shahram and Boudreau, Gary and Srinivas, Kothapalli Venkata},
   doi = {10.1109/comst.2021.3135119},
   issn = {1553877X},
   issue = {1},
   journal = {IEEE Communications Surveys and Tutorials},
   pages = {611-652},
   title = {User-Centric Cell-Free Massive {MIMO} Networks: A Survey of Opportunities, Challenges and Solutions},
   volume = {24},
   year = {2022}
}

@inproceedings{Zaher2021,
   author={M. Zaher and {Ö. T. Demir} and E. Björnson and M. Petrova},
  booktitle={55th Asilomar Conference on Signals, Systems, and Computers}, 
  title={Distributed {DNN} Power Allocation in Cell-Free Massive {MIMO}}, 
  year={2021},
  volume={},
  pages={722--726},
  doi={10.1109/IEEECONF53345.2021.9723371}
}

@article{Demir2021,
   author = {{Ö. T. Demir} and E. Björnson and L. Sanguinetti},
   doi = {10.1561/2000000109},
   journal = {Foundations and Trends in Signal Processing},
   pages = {162-472},
   title = {Foundations of User-Centric Cell-Free Massive {MIMO}},
   volume = {14},
   year = {2021}
}

@article{Chakraborty2021,
  author  = {S. Chakraborty and {Ö. T. Demir} and E. Björnson and P. Giselsson},
  title   = {Efficient Downlink Power Allocation Algorithms for Cell-Free Massive {MIMO} Systems},
  journal = {IEEE Open Journal of the Communications Society},
  year    = {2021},
  volume  = {2},
  pages   = {168--186},
  doi     = {10.1109/OJCOMS.2020.3044280}
}

@article{Bjornson2020,
   author = {Emil Björnson and Luca Sanguinetti},
   doi = {10.1109/TCOMM.2020.2987311},
   issn = {15580857},
   issue = {7},
   journal = {IEEE Transactions on Communications},
   pages = {4247-4261},
   title = {Scalable Cell-Free Massive {MIMO} Systems},
   volume = {68},
   year = {2020}
}

@ARTICLE{NikbakhtLozano2020,
  author={Nikbakht, Rasoul and Mosayebi, Reza and Lozano, Angel},
  journal={IEEE Wireless Communications Letters}, 
  title={Uplink Fractional Power Control and Downlink Power Allocation for Cell-Free Networks}, 
  year={2020},
  volume={9},
  pages={774-777},
  doi={10.1109/LWC.2020.2969404}}

@article{Bjornson2020competitive,
  author  = {Björnson, Emil and Sanguinetti, Luca},
  title   = {Making Cell-Free Massive {MIMO} Competitive With {MMSE} Processing and Centralized Implementation},
  journal = {IEEE Transactions on Wireless Communications},
  year    = {2020},
  volume  = {19},
  pages   = {77--90},
  doi     = {10.1109/TWC.2019.2941478}
}

@article{Interdonato2019,
   author = {Giovanni Interdonato and Emil Björnson and Hien Quoc Ngo and Pål Frenger and Erik G. Larsson},
   doi = {10.1186/s13638-019-1507-0},
   issn = {16871499},
   issue = {1},
   journal = {EURASIP Journal on Wireless Communications and Networking},
   title = {Ubiquitous Cell-Free Massive {MIMO} Communications},
   articleno = {197},
   pages = {197},
   volume = {2019},
   year = {2019}
}

@article{Zhang2019paradigm,
  author  = {Zhang, Jiayi and Chen, Shuaifei and Lin, Yan and Zheng, Jiakang and Ai, Bo and Hanzo, Lajos},
  title   = {Cell-Free Massive {MIMO}: A New Next-Generation Paradigm},
  journal = {IEEE Access},
  year    = {2019},
  volume  = {7},
  pages   = {99878--99888},
  doi     = {10.1109/ACCESS.2019.2930208}
}

@inproceedings{Interdonato2019scalability,
  author    = {Interdonato, Giovanni and Frenger, P{\aa}l and Larsson, Erik G.},
  title     = {Scalability Aspects of Cell-Free Massive {MIMO}},
  booktitle = {IEEE International Conference on Communications},
  year      = {2019},
  pages     = {1--6},
  doi       = {10.1109/ICC.2019.8761828}
}

@article{Bashar2019,
  author  = {Bashar, Manijeh and Cumanan, Kanapathippillai and Burr, Alister G. and Debbah, M{\'e}rouane and Ngo, Hien Quoc},
  title   = {On the Uplink Max--Min {SINR} of Cell-Free Massive {MIMO} Systems},
  journal = {IEEE Transactions on Wireless Communications},
  year    = {2019},
  volume  = {18},
  pages   = {2021--2036},
  doi     = {10.1109/TWC.2019.2892463}
}

@inproceedings{Chakraborty2019,
  author    = {Chakraborty, Sucharita and Björnson, Emil and Sanguinetti, Luca},
  title     = {Centralized and Distributed Power Allocation for Max-Min Fairness in Cell-Free Massive {MIMO}},
  booktitle = {53rd Asilomar Conference on Signals, Systems, and Computers},
  year      = {2019},
  pages     = {576--580},
  doi       = {10.1109/IEEECONF44664.2019.9048903}
}

@article{Ngo2017,
   author = {Hien Quoc Ngo and Alexei Ashikhmin and Hong Yang and Erik G. Larsson and Thomas L. Marzetta},
   doi = {10.1109/TWC.2017.2655515},
   issn = {15361276},
   issue = {3},
   journal = {IEEE Transactions on Wireless Communications},
   pages = {1834-1850},
   title = {Cell-Free Massive {MIMO} Versus Small Cells},
   volume = {16},
   year = {2017}
}

@article{Nayebi2017,
   author = {Elina Nayebi and Alexei Ashikhmin and Thomas L. Marzetta and Hong Yang and Bhaskar D. Rao},
   doi = {10.1109/TWC.2017.2698449},
   journal = {IEEE Transactions on Wireless Communications},
   issue = {7},
   pages = {4445-4459},
   title = {Precoding and Power Optimization in Cell-Free Massive {MIMO} Systems},
   volume = {16},
   year = {2017}
}

@article{Buzzi2017,
  author  = {Buzzi, Stefano and D'Andrea, Carmen},
  title   = {Cell-Free Massive {MIMO}: User-Centric Approach},
  journal = {IEEE Wireless Communications Letters},
  year    = {2017},
  volume  = {6},
  pages   = {706--709},
  doi     = {10.1109/LWC.2017.2734893}
}

@article{Bjornson2017book,
  author  = {Björnson, Emil and Hoydis, Jakob and Sanguinetti, Luca},
  title   = {Massive {MIMO} Networks: Spectral, Energy, and Hardware Efficiency},
  journal = {Foundations and Trends in Signal Processing},
  year    = {2017},
  volume  = {11},
  number  = {3--4},
  pages   = {154--655},
  doi     = {10.1561/2000000093}
}

@article{Larsson2014,
   author = {Erik G. Larsson and Ove Edfors and Fredrik Tufvesson and Thomas L. Marzetta},
   doi = {10.1109/MCOM.2014.6736761},
   issn = {01636804},
   issue = {2},
   journal = {IEEE Communications Magazine},
   pages = {186-195},
   title = {Massive {MIMO} for Next Generation Wireless Systems},
   volume = {52},
   year = {2014}
}

@book{HornJohnson2013,
  author    = {Horn, Roger A. and Johnson, Charles R.},
  title     = {Matrix Analysis},
  edition   = {2nd},
  publisher = {Cambridge University Press},
  address   = {Cambridge, UK},
  year      = {2013}
}

@article{Marzetta2010,
   author = {Thomas L. Marzetta},
   doi = {10.1109/TWC.2010.092810.091092},
   issn = {15361276},
   issue = {11},
   journal = {IEEE Transactions on Wireless Communications},
   pages = {3590-3600},
   title = {Noncooperative Cellular Wireless with Unlimited Numbers of Base Station Antennas},
   volume = {9},
   year = {2010}
}

@article{Chiang2008,
  author  = {Chiang, Mung and Hande, Prashanth and Lan, Tian and Tan, Chee Wei},
  title   = {Power Control in Wireless Cellular Networks},
  journal = {Foundations and Trends in Networking},
  year    = {2008},
  volume  = {2},
  pages   = {381--533},
  doi     = {10.1561/1300000009}
}

@article{BocheSchubert2008,
  author  = {Boche, Holger and Schubert, Martin},
  title   = {Concave and Convex Interference Functions---General Characterizations and Applications},
  journal = {IEEE Transactions on Signal Processing},
  year    = {2008},
  volume  = {56},
  pages   = {4951--4965},
  doi     = {10.1109/TSP.2008.928093}
}

@article{Wiesel2006,
  author  = {Wiesel, Ami and Eldar, Yonina C. and Shamai, Shlomo},
  title   = {Linear Precoding via Conic Optimization for Fixed {MIMO} Receivers},
  journal = {IEEE Transactions on Signal Processing},
  year    = {2006},
  volume  = {54},
  pages   = {161--176},
  doi     = {10.1109/TSP.2005.861073}
}

@article{Sung2005,
  author  = {Sung, Chi Wan and Leung, Kin Kwong},
  title   = {A Generalized Framework for Distributed Power Control in Wireless Networks},
  journal = {IEEE Transactions on Information Theory},
  year    = {2005},
  volume  = {51},
  pages   = {2625--2635},
  doi     = {10.1109/TIT.2005.850045}
}

@article{Peel2005,
  title={A vector-perturbation technique for near-capacity multiantenna multiuser communication-part {I}: channel inversion and regularization},
  author={Peel, Christian B and Hochwald, Bertrand M and Swindlehurst, A Lee},
  journal={IEEE Transactions on Communications},
  volume={53},
  pages={195--202},
  year={2005},
  publisher={IEEE}
}

@article{SchubertBoche2004,
  author  = {Schubert, Martin and Boche, Holger},
  title   = {Solution of the Multiuser Downlink Beamforming Problem With
              Individual {SINR} Constraints},
  journal = {IEEE Transactions on Vehicular Technology},
  year    = {2004},
  volume  = {53},
  pages   = {18--28},
  doi     = {10.1109/TVT.2003.819629}
}

@book{Boyd2004,
   author = {Stephen Boyd and Lieven Vandenberghe},
   title = {Convex Optimization},
   publisher = {Cambridge University Press},
   address = {Cambridge, UK},
   year = {2004}
}

@book{KrantzParks2002,
    author    = {Krantz, Steven G. and Parks, Harold R.},
    title     = {A Primer of Real Analytic Functions},
    edition   = {2nd},
    publisher = {Birkhäuser},
    address   = {Boston, MA},
    year      = {2002}
  }

@article{Yates1995,
   author = {Roy D. Yates},
   doi = {10.1109/49.414651},
   journal = {IEEE Journal on Selected Areas in Communications},
   issue = {7},
   pages = {1341-1347},
   title = {A Framework for Uplink Power Control in Cellular Radio Systems},
   volume = {13},
   year = {1995}
}

@article{Grandhi1995,
  author  = {Grandhi, Sudheer A. and Zander, Jens and Yates, Roy},
  title   = {Constrained Power Control},
  journal = {Wireless Personal Communications},
  year    = {1995},
  volume  = {1},
  issue  = {4},
  pages   = {257--270},
  doi     = {10.1007/BF01098870}
}

@article{FoschiniMiljanic1993,
   author = {Gerard J. Foschini and Zoran Miljanic},
   doi = {10.1109/25.260747},
   journal = {IEEE Transactions on Vehicular Technology},
   issue = {4},
   pages = {641-646},
   title = {A Simple Distributed Autonomous Power Control Algorithm and Its Convergence},
   volume = {42},
   year = {1993}
}

@article{Zander1992distributed,
  author  = {Zander, Jens},
  title   = {Distributed Cochannel Interference Control in Cellular Radio Systems},
  journal = {IEEE Transactions on Vehicular Technology},
  year    = {1992},
  volume  = {41},
  pages   = {305--311},
  doi     = {10.1109/25.155977}
}

@article{Zander1992,
  author  = {Zander, Jens},
  title   = {Performance of Optimum Transmitter Power Control in Cellular
             Radio Systems},
  journal = {IEEE Transactions on Vehicular Technology},
  year    = {1992},
  volume  = {41},
  pages   = {57--62}
}
